%% file: 00-main.tex
\pdfoutput=1
\PassOptionsToPackage{dvipsnames,table}{xcolor}
\documentclass[sigconf,nonacm]{acmart}

\usepackage{tabularx}
\usepackage{algorithm}
\usepackage{algpseudocode}
\usepackage{xspace}
\usepackage{enumitem}
\usepackage{pifont}
\usepackage{tcolorbox}
\usepackage{xurl}

\tcbset{
  colback=gray!10,
  colframe=black,
  boxrule=0.5pt,
  arc=1mm,
  left=1mm,
  right=1mm,
  top=1mm,
  bottom=1mm
}

\definecolor{customblue}{HTML}{006ca6}
\definecolor{customgreen}{HTML}{009264}
\definecolor{custombrown}{HTML}{b80d57}
\hypersetup{
  colorlinks = true,
  linkcolor = customblue,
  anchorcolor = purple,
  citecolor = customgreen,
  filecolor = purple,
  urlcolor = black,
  pdftitle = {PrivGate: On-Device Disclosure Control against Cumulative Privacy Leakage in LLM Conversations}
}

\newcommand{\sys}{\textsc{PrivGate}\xspace}

\newcommand{\one}{({\em i}\/) }
\newcommand{\two}{({\em ii}\/) }
\newcommand{\three}{({\em iii}\/) }
\newcommand{\four}{({\em iv}\/) }

\begin{document}

\title[\textsc{PrivGate}: On-Device Disclosure Control against Cumulative Privacy Leakage in LLM Conversations]{\textsc{PrivGate}: On-Device Disclosure Control against Cumulative Privacy Leakage in LLM Conversations}

\author{Yaxuan Xie}
\affiliation{%
  \institution{Huazhong University of Science and Technology}
  \city{Wuhan}
  \country{China}
}
\email{yaxuanxie@hust.edu.cn}

\author{Pengcheng Xia}
\affiliation{%
  \institution{Huazhong University of Science and Technology}
  \city{Wuhan}
  \country{China}
}
\email{xpc357@hust.edu.cn}

\author{Liu Wang}
\affiliation{%
  \institution{Huazhong University of Science and Technology}
  \city{Wuhan}
  \country{China}
}
\email{liuwang@hust.edu.cn}

\author{Haoyu Wang}
\affiliation{%
  \institution{Huazhong University of Science and Technology}
  \city{Wuhan}
  \country{China}
}
\email{haoyuwang@hust.edu.cn}

\input{01-abstract}

\maketitle

\input{02-intro}
\input{background}
\input{threat}
\input{approach}
\input{evaluation}
\input{discussion}
\input{conclusion}
\input{ethicalANDopen}

\bibliographystyle{ACM-Reference-Format}
\bibliography{refs}

\appendix
\input{appendix}

\end{document}

%% file: 01-abstract.tex
\begin{abstract}
LLM-based conversational agents are increasingly used for diverse tasks via cloud-hosted services, exposing users to privacy risks when sensitive contextual information is disclosed.
In multi-turn interactions, disclosures that pose limited risk in isolation can accumulate into identifying profiles and make sensitive information attributable to a specific user. 
Existing prompt-side data-minimization methods largely process each request independently and therefore overlook this cross-turn risk. To address this challenge, we present \sys, an on-device disclosure-control layer that performs task-grounded data minimization under cumulative privacy constraints.
It evaluates candidate disclosures against a compact ledger of prior releases along two axes, identifiability and potential harm, producing a task-preserving minimized prompt or blocking transmission when no feasible release exists.
In a controlled cross-turn attack evaluation over 170 six-turn conversations, \sys markedly delays identity resolution across turns and reduces final unique identity resolution and sensitive attribution from 91.2\% for both metrics in the unprotected setting to 9.4\% and 7.1\%, respectively, substantially outperforming two prompt-side baselines without cross-turn tracking.
It preserves 97.2\% of unprotected accuracy on MedQA and 90.2\% of unprotected utility on PUPA while removing all annotated task-irrelevant privacy facts. Deployment experiments demonstrate reliable local semantic analysis across several compact models, with mean end-to-end pipeline latencies of 0.95--2.67\,s per turn on a laptop GPU. In agent-based simulations, interventions occur in 10.4\% of user turns, most affected sessions resume, and extended sessions reach their objectives.
These results support the effectiveness and on-device feasibility of session-aware disclosure control under the evaluated settings.

\end{abstract}

%% file: 02-intro.tex
\section{Introduction}
\label{sec:intro}

Large language model (LLM)-based conversational agents such as OpenAI’s ChatGPT~\cite{openai2022chatgpt} can understand user intent, maintain context, and assist users with diverse personal and
professional tasks through natural-language interaction~\cite{papneja2025selfdisclosure,mireshghallah2024trustnobot,zhang-etal-2024-fairgame}.
To obtain accurate and useful responses, users often provide detailed task-relevant context in their prompts.
Such context may contain personal or sensitive information, particularly when the requested task involves personalized assistance~\cite{mireshghallah2024trustnobot,croes2024digitalconfessions,papneja2025selfdisclosure}. 
Prior work has documented \textbf{excessive disclosure} in LLM conversations, where users reveal sensitive or identifying details beyond what is necessary for the current task~\cite{papneja2025selfdisclosure,croes2024digitalconfessions,dou2024reducing}.
Such unnecessary disclosures increase privacy exposure without improving task utility.

Beyond unnecessary disclosure within individual prompts, multi-turn interactions introduce a distinct cumulative risk. 
Many real-world uses of LLM-based conversational agents unfold over \textit{multiple turns}, during which users progressively refine their goals by providing additional privacy-relevant context to clarify intent, coordinate actions, or personalize outputs. 
Consider a travel-planning session. In an early turn, the user may provide seemingly low-stakes task context (e.g., \textit{``I’m traveling to Paris starting on Oct.~1. Can you check the weather and suggest what to pack?''}). 
In a later turn, the user may disclose sensitive health information necessary for a medical query (e.g., \textit{``I'm taking medication for anxiety and am worried about its side effects while traveling. What should I watch out for?''}).
The user may then provide stronger identity cues for a subsequent task (e.g., \textit{``Please draft a ready-to-send late-check-in message to my hotel and include my full name, Alice Chen, and my contact number,
+1-202-555-0147.''}). 
Each disclosure in this interaction appears reasonable and task-justified when considered in isolation. 
Yet their aggregation across turns gives rise to \textbf{cumulative disclosure}: when combined, disclosures made for different
turn-level purposes can form a rich and more identifying profile, linking real-world identity cues with personal attributes, preferences, and sensitive information. This accumulation effect can substantially amplify privacy risk beyond what any individual turn would suggest.

In many real-world deployments, interactions with LLM-based conversational agents are mediated through remote APIs or cloud-hosted interfaces, meaning that user messages leave the device and may be processed by service-side systems or retained in logs for operational or analytical purposes~\cite{openai2025yourdata,openai2025enterpriseprivacy,edpb2025llmprivacy}.
Moreover, seemingly task-relevant follow-up questions from conversational systems may elicit additional disclosures (e.g., \textit{``To help draft the message, could you share your full name and contact details?''}), causing privacy-relevant information to accumulate progressively across turns~\cite{bagdasaryan2024airgap,piol2024promptinjection}.
Client-side intermediaries, such as browser extensions, have also been observed to capture and transmit full conversational histories~\cite{bradbury2025chromeextension}.
These deployment and data-handling practices broaden the exposure surface of session-level conversation histories.
If such histories are exposed (e.g., through unauthorized access to retained logs, insider misuse, compromised intermediaries, or a data breach), an attacker can combine identity cues, contextual attributes, and sensitive disclosures revealed at different points in the interaction. With auxiliary information, these accumulated cues may allow the attacker to link the session to a real-world identity and attribute sensitive information elsewhere in the session to that individual. The resulting profile can then facilitate concrete downstream attacks, such as highly personalized phishing or social-engineering messages~\cite{jagatic2007socialphishing}, account-recovery attacks that exploit disclosed personal facts~\cite{bonneau2015secrets}, or doxxing and blackmail~\cite{citron2014hatecrimes,solove2006taxonomy}.
Crucially, these attacks exploit the aggregation of disclosures across an entire conversational session, rather than any single message in isolation.

Prior approaches commonly operationalize \textit{data minimization} at the level of individual user prompts, transforming each prompt before it is sent to a cloud-hosted model.
Typical techniques include detecting and redacting privacy-relevant entities, replacing identifiers with typed placeholders or abstractions, or rewriting prompts to remove seemingly unnecessary details~\cite{chong2024casper,dou2024reducing,zhou2025rescriber,chen-etal-2023-has,zhou-etal-2023-textobfuscator,zhang-etal-2025-dyntext,yue-etal-2021-differential}.
Although these techniques can reduce turn-level exposure, existing methods typically make sanitization decisions without an explicit representation of the session's cumulative disclosure state.
Consequently, a disclosure that appears acceptable in isolation may still substantially increase session-level privacy risk when combined with cues released in earlier turns.
This gap underscores the need for data minimization mechanisms that condition each disclosure decision on prior disclosures and explicitly control cumulative exposure across a conversational session.

\begin{figure}[t]
  \centering
  \includegraphics[width=\columnwidth]{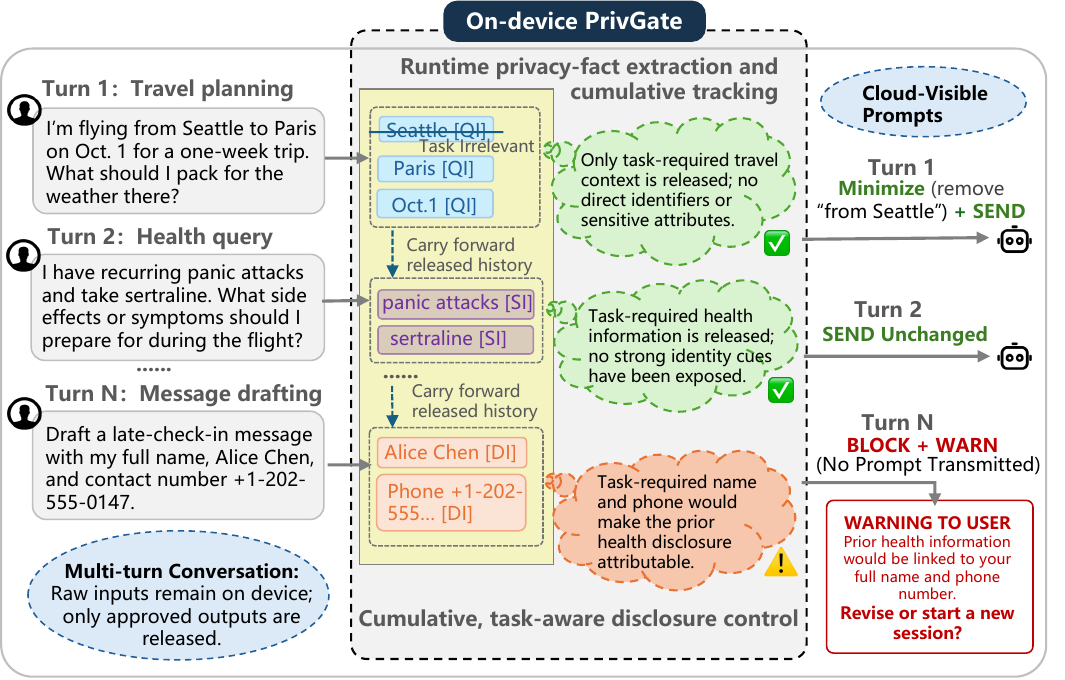}
  \caption{An illustrative three-turn example of \sys.}
  \label{fig:teaser}
\end{figure}

In this work, we formulate conversational privacy protection as sequential, task-grounded disclosure control under cumulative exposure constraints.
We propose \sys, an on-device pre-transmission layer that conditions each release on the privacy facts already visible to the cloud service. At each turn, \sys extracts privacy facts, assesses their utility for the current task, and evaluates candidate releases with a compact released-information ledger under identifiability and potential-harm constraints. 
It preserves task-required information, suppresses task-irrelevant facts, and selectively retains optional task-relevant context. If the task-required release itself violates either cumulative constraint, \sys blocks the turn locally and warns the user to revise the request.
As illustrated in \autoref{fig:teaser}, \sys removes a departure location that is unnecessary for the travel-planning request and permits task-required health information without exposing strong identity cues. When a later request introduces a name and contact number that would make the prior health disclosure attributable, \sys blocks the request before transmission and warns the user. Only privacy-feasible, task-preserving prompts leave the device, while raw inputs, intermediate analyses, and the disclosure ledger remain local.

Our evaluation shows that, against a cross-turn linkage attacker observing cumulative released history at each turn, \sys markedly delays identity resolution across the evaluated six-turn interactions and reduces final unique identity resolution and sensitive attribution from 91.2\% for both metrics in the unprotected setting to 9.4\% and 7.1\%, respectively, substantially outperforming both prompt-side baselines without cross-turn tracking. It retains 97.2\% of unprotected accuracy on MedQA and 90.2\% of unprotected utility on PUPA while removing all annotated task-irrelevant privacy facts. Several compact small language models (SLMs) achieve privacy-fact extraction F1 scores of 0.975--0.985,  while \sys's mean end-to-end latency ranges from 0.95 to 2.67\,s per turn across the evaluated local-model configurations. In the agent-based simulations, interventions occur on 10.4\% of user turns, most affected sessions resume, and all extended sessions reach their specified objectives.
To support reproducibility, we open-source \sys's implementation, constructed datasets, evaluation artifacts, and simulation scenarios~\cite{repo}.
In summary, we make the following contributions:

\begin{itemize}
  \item We characterize cumulative disclosure as a distinct privacy risk in multi-turn LLM-based conversations, where benign disclosures across turns can compound into linkable identity signals, and formulate its mitigation as a session-aware disclosure-control problem in which each release is constrained by the information already exposed.

  \item We present \sys, an on-device data-minimization layer that combines task-grounded utility modeling, a persistent released-information ledger, dual-axis privacy risk scoring, and privacy-constrained disclosure selection. It preserves task-required information in transmitted prompts and blocks locally when no task-feasible release satisfies the cumulative privacy constraints.

  \item We construct a PMW dataset for controlled evaluation of cross-turn linkage and evaluate \sys across privacy protection, downstream utility, on-device component reliability, latency, and simulated interaction burden. The results demonstrate substantial reductions in identity resolution and sensitive attribution while preserving task utility under the evaluated deployment settings.
\end{itemize}

%% file: background.tex
\section{Background and Related Work} 
\label{sec:background}

\subsection{Privacy Issues in LLM-based Conversational Agents}
\label{sec:bg-exposure}
Privacy risks in LLM-based conversational agents arise at multiple layers, including system deployment and data handling, model behavior, and user interaction.

\textbf{\textit{Transcript exposure in deployed systems.}}
Reports~\cite{edpb2025llmprivacy,openai2025yourdata,openai2025enterpriseprivacy} suggest that cloud-hosted conversational agents expose user messages to service-side processing and, depending on the deployment, retention in operational, safety, analytical, or debugging logs, raising important privacy concerns.
Additionally, client-side intermediaries and third-party software have been reported to intercept or exfiltrate LLM chat prompts and responses, expanding the attack surface~\cite{bradbury2025chromeextension,lakshmanan2025featuredchrome,techradar2025urbanvpn}.

\textbf{\textit{LLM memorization risks.}}
Prior work has shown that LLMs can retain and reproduce precise details from their training data, giving rise to memorization-related privacy risks~\cite{carlini2021extracting,nasr2025scalableextraction,staab2024beyondmemorization}. When personal or sensitive information appears in training corpora, such memorization can result in unintended disclosure through model outputs. 
Empirical studies suggest that simple, targeted prompting strategies can steer models toward reproducing memorized content~\cite{carlini2021extracting,nasr2025scalableextraction}. 
Related work further shows that instruction-based safeguards alone may not prevent confidential information from being elicited through iterative prompting~\cite{mireshghallah2024cansecret}.

\textbf{\textit{Inadvertent user over-disclosure.}}
Privacy exposure in LLM-based conversational systems is also strongly shaped by user behavior during interaction. 
Users often provide rich free-form context to elicit accurate assistance, but this context frequently contains personal or sensitive details beyond what the task strictly requires~\cite{papneja2025selfdisclosure,croes2024digitalconfessions}.
Empirical analyses of real-world human-LLM conversations find that personally identifiable information (PII) and other sensitive disclosures occur frequently in practice~\cite{mireshghallah2024trustnobot}.
Even ``privacy-conscious'' users may inadvertently reveal sensitive information through indirect cues, where seemingly benign wording or contextual cues implicitly encode private attributes~\cite{ngong-etal-2025-protecting,mccallister2010pii}.
Conversational systems may also elicit additional details through seemingly task-relevant follow-up questions, while compromised components can amplify this tendency through context-dependent triggers or manipulated responses~\cite{bagdasaryan2024airgap,das2025beyondjailbreaking,piol2024promptinjection}.

\subsection{Prompt-Side Data Minimization}
\label{sec:bg-prompt-minimization}

Data minimization has long been recognized as a core privacy principle, requiring the collection and disclosure of information to be limited to what is necessary for a specified purpose~\cite{gdpr2016,cavoukian2009privacybydesign}.
In the context of LLM-based conversations, prompt-side privacy protection can be viewed as a form of data minimization in which user inputs are transformed to reduce unnecessary or excessive disclosure before being processed by a cloud-hosted model.
A growing body of work has proposed prompt-side mechanisms for this purpose~\cite{chong2024casper,zhou2025rescriber,chen-etal-2023-has,chowdhury2025preeempt,shen2024firethief}.
Many of these approaches first identify privacy-relevant spans using pattern matching, named-entity recognition (NER), classifiers, or schema-guided extractors, and then redact, replace, or generalize the detected information.
For example, a name may be replaced with a typed placeholder such as \texttt{<NAME>}, while a street address may be generalized to a city-level location~\cite{chong2024casper,dou2024reducing}.
Some methods provide formal privacy guarantees, such as differential privacy, by applying randomized text transformations that bound the distinguishability of outputs produced from neighboring inputs~\cite{yue-etal-2021-differential,chen-etal-2023-customized,du-etal-2023-dpforward}.

Applying data minimization in LLM-based conversational settings presents a practical challenge: determining what information is actually \textit{``necessary''} for a given task is inherently context-dependent and often underspecified.
Overly aggressive or task-misaligned minimization can degrade response quality and prompt users to restate removed details, potentially with more specific identifiers, to compensate for lost context~\cite{kan2023remoteconversationalprivacy,ngong-etal-2025-protecting}.
To address this tension, some work approximates ``necessity'' with hand-crafted rules, retaining information that directly affects the requested output while dropping incidental details (e.g., retaining a destination for travel advice while removing an incidental phone number or street address)~\cite{chong2024casper}.
Other approaches rely on LLM-based relevance assessment (LLM-as-a-judge) to label candidate spans as task-required or incidental, and then rewrite the prompt accordingly~\cite{zhou2025operationalizing,chowdhury2025preeempt}.
Complementary approaches explore user-in-the-loop disclosure support, which surfaces privacy warnings or risk indicators and offers rewriting or redaction suggestions at prompt time, leaving the final decision to users~\cite{zhou2025rescriber}.

\subsection{Cumulative Disclosure and Cross-Turn Linkage}
\label{sec:bg-cumulative}

In human-LLM interactions, a multi-turn conversation exposes a sequence of disclosures that can be linked retrospectively. Identity cues revealed in one turn can make sensitive disclosures elsewhere in the session attributable to a user or session persona~\cite{dou2024reducing,mireshghallah2024trustnobot,garza2025prvl,edpb2025llmprivacy}.
Even when individual disclosures appear innocuous in isolation, their aggregation (potentially together with auxiliary information) can narrow the anonymity set of plausible users, as established in re-identification research on quasi-identifiers~\cite{sweeney2002k,demontjoye2013unique,narayanan2008robust,ohm2010broken}.
Once sensitive attributes become attributable to an identifiable individual, privacy exposure can translate into concrete harms, including reputational damage, harassment, coercion, account compromise, doxxing, or blackmail~\cite{solove2006taxonomy,citronSolove2022privacyharms,citron2014hatecrimes,bonneau2015secrets}.

Contextual integrity provides a complementary view in which the appropriateness of information flow depends on its social context and transmission norms~\cite{nissenbaum2004contextualintegrity,nissenbaum2009privacyincontext}. Applied to multi-turn conversations, this perspective suggests that disclosures appropriate for distinct turn-level purposes may become privacy-sensitive when retained and combined within the same session history.
Recent benchmarks and auditing frameworks evaluate whether LLMs and agentic systems respect contextual privacy constraints during interaction~\cite{tang-etal-2022-confidant,mireshghallah2024cansecret,shao2024privacylens,li2025privaci,das2025beyondjailbreaking}. 
While these works reveal important privacy failures in contextual or interactive settings, they primarily audit model or agent behavior rather than providing prompt-side control over user-originated disclosures or limiting the incremental linkage risk created across a cloud-visible session.

Existing prompt-side data-minimization methods address a complementary layer but generally make release decisions at the level of individual prompts without explicitly tracking privacy-relevant cues already disclosed in the session.
Consequently, they do not directly assess whether a new disclosure completes an identifying combination or makes sensitive information elsewhere in the session more attributable.
Together, these gaps motivate session-aware mechanisms that condition each release decision on prior disclosures and explicitly control cumulative exposure across turns.

%% file: threat.tex
\section{Threat Model}
\label{sec:threat}

\begin{figure}[t]
  \centering
  \includegraphics[width=\columnwidth]{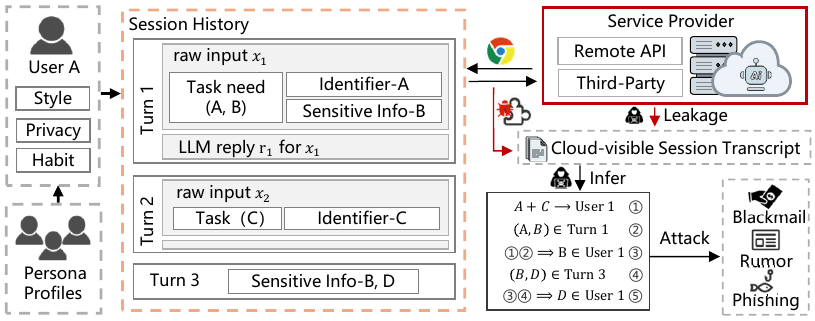}
  \caption{\textbf{Threat model.} An adversary obtains the cloud-visible transcript of a multi-turn session and performs cross-turn linkage over identity cues and sensitive disclosures, enabling attribution of sensitive content to a real-world user or session persona and subsequent attacks such as targeted phishing.}
  \label{fig:threat}
\end{figure}

We consider a setting where a user interacts with a cloud-hosted LLM service via a multi-turn chat session.
We use ``service'' to denote the remote service-side components that may process or observe transmitted conversation content, including the API front-end, the logging/telemetry stack, the downstream LLM endpoint, and any integrated remote APIs or plugins.
At turn $t$, let $x_t$ denote the user message received by the cloud service and $r_t$ the corresponding service reply.
We focus on privacy information released through user messages and denote the cloud-visible prompt history by
$h^{u}=\langle x_1,\ldots,x_T\rangle$.
We assume that an adversary obtains this accumulated prompt history of a target session, for example through unauthorized access to retained logs, insider misuse, compromised client-side intermediaries, or data breaches~\cite{techradar2025urbanvpn,bradbury2025chromeextension,lakshmanan2025featuredchrome}; the adversary then performs cross-turn linkage over its content, enabling downstream attacks (see \autoref{fig:threat}).

\textit{\textbf{Adversary's goals.}}
We assume that the obtained transcript is detached from service-side account metadata: it is indexed by a random session identifier, and the adversary does not directly observe the user-to-session mapping. Identity cues explicitly disclosed within the conversation text remain visible.
This assumption isolates linkage through transcript content from linkage through account or network metadata.
The adversary's objective is \emph{cross-turn attribution via linkage}. Specifically, it seeks two outcomes: \one link the target session transcript to a specific real-world user or session persona\footnote{A session persona denotes a persistent profile that can be distinguished within a candidate population even when it cannot be mapped to a specific real-world identity.} by combining identity-relevant cues disclosed across turns; and \two identify sensitive facts disclosed elsewhere in the transcript and associate those facts with that user or persona.

\textit{\textbf{Adversary's capabilities.}}
The adversary can perform arbitrary offline analysis over the obtained session transcript and can leverage auxiliary information, such as public webpages, rosters, open-source intelligence (OSINT), or background knowledge.
Concretely, we model a generic attribution pipeline with the following capabilities:
\one \textbf{Extract} direct identifiers, quasi-identifiers, and sensitive content from the transcript using standard NLP tools (e.g., regex or NER), embedding-based similarity, or LLM-assisted parsing.
\two \textbf{Correlate} privacy-relevant cues across turns within the same session using exact or near matches on extracted entities and semantic or contextual relations.
\three \textbf{Resolve} the session to a real-world identity or a distinguishable session persona by linking accumulated identity cues with auxiliary information.
\four \textbf{Attribute} the extracted or inferred sensitive facts to the resolved user or session persona, thereby constructing a sensitive profile of the target.

\textit{\textbf{Scope.}}
Our threat model focuses on cross-turn linkage within a single exposed session transcript.
We do not address cross-session or long-term user profiling where the adversary joins sessions via account metadata, IP addresses, cookies, or other provider-side identifiers, as such linkage operates outside the textual transcript and cannot be mitigated by prompt-side minimization alone.
We target a passive transcript-view adversary that analyzes the obtained history but does not modify user messages, service replies, or the interaction process. 
Our defense aims to weaken \emph{resolve} and \emph{attribute} by limiting the co-exposure of identity cues and sensitive disclosures across turns. Active manipulation by the service, such as adversarial questioning or response steering, falls outside our scope.
We assume that the on-device prompt-side protection executes in a trusted environment. Other client-side intermediaries may be untrusted, but are assumed to observe only post-protection content. Any compromise that exposes raw user input before this protection is applied falls outside our scope.

%% file: approach.tex
\section{Design Rationale}

Our threat model yields two requirements for defense design. First, because the adversary correlates disclosures across turns, protection must account for what the service has already observed rather than process each message independently. Second, because the adversary seeks both to resolve the user or persona behind a session and to identify sensitive facts pertaining to that target, protection must control identity-linkage evidence and harmful exposure together. Satisfying these security requirements without undermining the task utility introduces a third practical requirement: disclosure decisions must be grounded in the user's current task. These requirements motivate the following three design principles.

\textbf{\textit{Account for prior disclosures.}}
The adversary can combine cues released across turns, so a fact that poses limited risk in isolation may substantially increase linkage or attribution risk when combined with facts already visible to the service. Because disclosure is irreversible, minimizing a later message cannot retract earlier exposure. Protection must therefore maintain a session-level view of cloud-visible releases and condition each new disclosure decision on that state.

\textbf{\textit{Control both identifiability and potential harm.}}
The adversary seeks both to resolve the real-world user or session persona behind a session and to identify sensitive facts pertaining to that target. Identity cues may increase identifiability without being sensitive themselves, whereas sensitive or directly actionable disclosures may create harm without directly revealing identity. 
When these forms of information co-occur in the cloud-visible history, sensitive disclosures become more readily attributable to a specific target and more susceptible to targeted misuse. Protection must therefore constrain identifiability and potential harm jointly over the accumulated released information.

\textbf{\textit{Preserve task utility under disclosure constraints.}}
Suppressing every personal fact would reduce privacy exposure but could also make the user's task infeasible or degrade the resulting response. Conversely, retaining every potentially useful fact would allow avoidable exposure to accumulate. Any transmitted request must therefore retain task-required information, while merely helpful information should be released only when permitted by the cumulative privacy constraints.

\section{\sys}
\label{sec:approach}

\begin{figure*}[t]
  \centering
  \includegraphics[width=\textwidth]{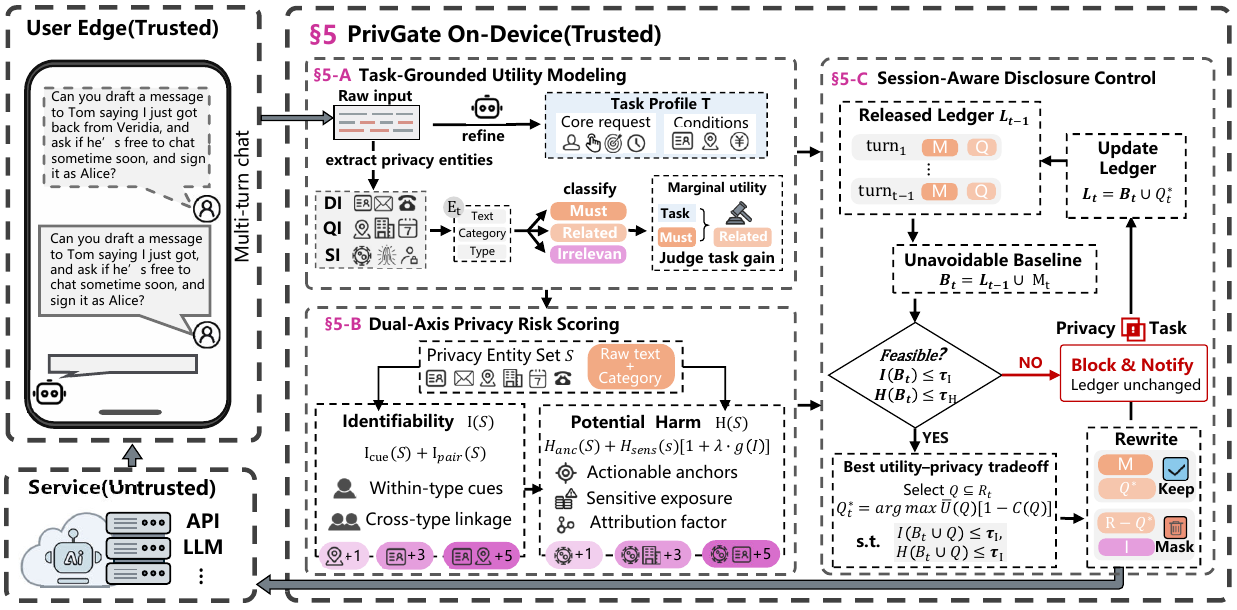}
  \caption{The overall framework of \sys. The per-turn pipeline runs four stages in sequence: \emph{privacy extraction} identifies candidate entities in $x_t$; \emph{task-grounded utility modeling} assigns extracted entities to task-utility buckets; \emph{dual-axis privacy risk scoring} estimates the identifiability and potential-harm cost of candidate releases against the current released set; and \emph{constrained disclosure control} chooses a privacy-feasible release plan and rewrites $x_t$ into the released prompt $y_t$ accordingly.
}
  \label{fig:minpriv-framework}
\end{figure*}

Guided by these principles, \sys is an on-device pre-transmission layer that combines task-grounded utility modeling with stateful, dual-axis disclosure control for cloud-hosted LLM conversations (\autoref{fig:minpriv-framework}). 
At turn $t$, let $x_t$ denote the raw user message available locally and $y_t$ the prompt released to the cloud service. \sys identifies privacy facts in $x_t$, assesses their utility for the current task, and evaluates candidate releases together with a compact ledger of facts already visible to the service.
\sys releases a task-preserving minimized prompt only when the resulting history satisfies both cumulative identifiability and potential-harm constraints; otherwise, it blocks the turn and warns the user. Only released prompts leave the device, while raw inputs, intermediate analyses, and the disclosure ledger remain local.

\subsection{Task-Grounded Utility Modeling}
\label{sec:approach-task}

At each turn, \sys first characterizes what privacy-relevant information appears in the current message and what information the current task requires.
It performs privacy-fact extraction and task profiling as two conceptually separate analyses, then assesses each extracted privacy fact in light of the task profile. Specifically, facts are classified as \textsc{Must}, \textsc{Related}, or \textsc{Irrelevant} according to their contribution to the task, and \textsc{Related} facts receive a finer-grained utility score. This stage does not decide disclosure; it produces the task-side inputs consumed by the subsequent cumulative risk assessment and disclosure control.
The exact prompts and output schemas used in these analyses are provided in our artifact.

\textbf{\textit{Privacy-fact extraction.}}
Drawing on established PII-protection and re-identification taxonomies~\cite{mccallister2010guide,sweeney2002kanonymity,narayanan2008robust}, \sys treats direct identifiers (DI, e.g., names and contact numbers), quasi-identifiers (QI, e.g., locations, times, and organizations), and sensitive information (SI, e.g., health, financial, and legal information) as privacy facts. The complete taxonomy and its subtypes are provided in Appendix~\ref{app:taxonomy}.
We use \emph{privacy fact} to denote an atomic piece of privacy-relevant information grounded in the user's input. For the current raw message $x_t$, the on-device SLM extracts a candidate privacy-fact set $E_t$, where each element pairs an atomic text span with its canonical subtype, e.g., \texttt{(Amy, name)}. Privacy-fact recognition is performed independently of task utility.

\textbf{\textit{Task profiling.}}
Separately, the on-device SLM constructs a task profile $T_t$ from the current message. The profile records the core task and the conditions indispensable to a correct response. 
For example, in turn~1 of \autoref{fig:teaser}, $T_t$ abstracts the request into a weather-aware packing task for a one-week trip and retains only two indispensable slots, the destination and travel date; the departure location is excluded because it does not affect the requested advice.
This compact representation lets subsequent analysis distinguish required facts from optional context.
The profile captures task requirements only; whether the corresponding privacy facts may be released is determined later under the cumulative privacy constraints.

\textbf{\textit{Task-utility labeling.}}
Given $T_t$ and $E_t$, the on-device SLM next evaluates how each candidate privacy fact contributes to the task and labels it as one of three task-utility roles: \textsc{Must}, \textsc{Related}, or \textsc{Irrelevant}. The labels are assigned through two ordered counterfactual tests. A fact is \textsc{Must} if, holding the remainder of the current request fixed, removing it makes the core task infeasible, leaves a required task object undefined, or prevents any requirement in $T_t$ from being satisfied. Among the remaining facts, a fact is \textsc{Irrelevant} if adding it to a context containing all \textsc{Must} facts produces no observable improvement in the expected task output. Every other fact is \textsc{Related}: the task remains feasible without it, but the fact may improve accuracy, constraint satisfaction, disambiguation, specificity, or actionability. We denote the three sets by $M_t$, $R_t$, and $\mathrm{Ir}_t$, respectively.
If the turn is transmitted, all facts in $M_t$ must be retained, whereas facts in $\mathrm{Ir}_t$ are suppressed. Facts in $R_t$ remain optional candidates and are passed to the privacy-constrained selector in \S\ref{sec:approach-opt}.
Note that a \textsc{Must} label denotes task necessity rather than permission to disclose: if $M_t$ is incompatible with the cumulative privacy constraints, \sys blocks the turn instead of removing required facts.

\textbf{\textit{Rationale for the \textsc{Related} role.}}
The three-role design follows from the distinction between task necessity and additional task value. A necessity-only classification would group optional but useful facts with irrelevant facts, potentially reducing response quality. A usefulness-based classification would group them with required facts, potentially increasing avoidable privacy exposure. The \textsc{Related} role isolates this intermediate case and passes the corresponding facts to the privacy-constrained selector, which determines their release under the cumulative privacy constraints.
This separation is particularly important in a stateful setting: a \textsc{Related} fact may be admissible early in a session but suppressed later as prior releases consume the remaining privacy budget.
Appendix~\ref{app:role-validation} provides empirical support for this design choice: retaining \textsc{Related} facts improved response utility in the open-ended cases, whereas many multiple-choice comparisons showed no measurable benefit despite additional disclosure. This pattern supports treating $R_t$ as a selectable candidate set whose release depends on task utility and the current privacy state.

\textbf{\textit{Utility scoring for \textsc{Related} facts.}}
\textsc{Related} privacy facts can contribute unequally to the current task. To distinguish and quantify these contributions, the on-device SLM evaluates each fact against a common reference consisting of the task profile and all \textsc{Must} facts, and assigns a coarse utility score of 1, 2, or 3. The three levels represent low, moderate, and high additional task value, respectively, and serve as discrete utility weights for the privacy-constrained selector. For turn $t$, let $e_i$ denote the $i$-th privacy fact in the \textsc{Related} set $R_t$ derived from $E_t$, and let $u_i\in\{1,2,3\}$ denote its assigned utility score.

\subsection{Dual-Axis Privacy Risk Scoring}
\label{sec:approach-risk}

To jointly constrain identity-linkage evidence and harmful exposure, \sys operationalizes the privacy constraints over a disclosed fact set $S$ through two set-level scores, identifiability $I(S)$ and potential harm $H(S)$.
Here, $S$ denotes the deduplicated union of previously released privacy facts and the facts considered for release at the current turn.

Selecting an optimal release requires evaluating multiple subsets of $R_t$. If $R_t$ contains $n$ optional facts, retaining or suppressing each fact yields $2^n$ possible release subsets. An exact search may need to examine all of them in the worst case.
Therefore, invoking the on-device SLM separately for every subset would make disclosure control prohibitively expensive.
\sys instead instantiates $I$ and $H$ as explicit set functions that can be evaluated locally and efficiently on the device for any candidate subset without additional model inference. 
Using the taxonomy subtypes assigned during privacy extraction
(Appendix~\ref{app:taxonomy}), \sys maps each fact to a fixed risk type. 
Before computing either score, exact duplicates across the released ledger and the current candidate set are counted once, because redisclosing an already visible fact introduces no new information under our set-based exposure model. 

\textbf{\textit{Identifiability.}}
Identifiability captures the evidence available to the adversary's
\emph{Resolve} step. \sys scores two sources of such evidence: 
\begin{equation}
I(S)=I_{\mathrm{cue}}(S)+I_{\mathrm{pair}}(S).
\label{eq:identifiability}
\end{equation}
The cue component $I_{\mathrm{cue}}(S)$ accumulates distinct facts within each risk type with diminishing contributions, reflecting partially overlapping linkage evidence. When different types co-occur, their configured pair contribution $I_{\mathrm{pair}}(S)$ is added once to capture the resulting cross-reference opportunity; for example, a name and a location can jointly narrow the candidate set more than either cue alone~\cite{sweeney2002kanonymity,narayanan2008robust,powar2023sok}.

\textbf{\textit{Potential harm.}}
Potential harm captures exposure relevant to the adversary's
\emph{Attribute} step and subsequent misuse. The raw potential-harm score is: 
\begin{equation}
    H_{\mathrm{act}}(S) + H_{\mathrm{sens}}(S)
\left[1+\lambda_{\mathrm{attr}}g(I(S))\right]
\label{eq:potential_harm}
\end{equation}
\sys separates directly actionable facts $H_{\mathrm{act}}(S)$, such as contact channels, account identifiers, and authentication secrets, from sensitive-content facts $H_{\mathrm{sens}}(S)$, such as health, financial, legal, and ideological information. The attribution term $g(I(S))$, scaled by $\lambda_{\mathrm{attr}}$, controls how identifiability amplifies the sensitive-content component, reflecting that stronger identity evidence makes disclosed sensitive facts easier to associate with a specific user or session persona. Authentication secrets trigger a hard override that forces the potential harm score above the configured release threshold. 

Under our set-based exposure model, both scores are monotone: adding a fact can leave either score unchanged or increase it, but cannot decrease it. This property supports the feasibility test used by the disclosure controller in \S\ref{sec:approach-opt}. 
Appendix~\ref{app:risk-spec} gives the complete set-function definitions
and operational parameters. 

\subsection{Session-Aware Disclosure Control}
\label{sec:approach-opt}

To account for prior disclosures, \sys conditions each release decision on the privacy facts already visible to the service. Let $L_{t-1}$ denote the set of privacy facts released before turn $t$. The current turn contributes the task-required facts $M_t$, which must be retained if the request is transmitted, and the optional facts $R_t$, from which the controller may select a subset $Q$. Because previous disclosures cannot be retracted and $M_t$ cannot be suppressed without changing the task, their union $B_t=L_{t-1}\cup M_t$ forms the required-release baseline.
To enforce privacy using the two set scores, \sys applies fixed cumulative
bounds $(\tau_I,\tau_H)$. 
A candidate release $S=B_t\cup Q$ is feasible only if $I(S)\leq\tau_I$ and $H(S)\leq\tau_H$. The controller first applies this test to the unavoidable baseline $B_t$. If $B_t$ violates either bound, the monotonicity established in \S\ref{sec:approach-risk} means that no superset formed by adding facts from $R_t$ can be feasible; \sys therefore blocks the turn locally and leaves the released ledger unchanged.

\textbf{\textit{Budget-normalized privacy cost.}}
Once the baseline $B_t$ is feasible, the unused capacity under each policy bound defines the remaining privacy budgets $s_I=\tau_I-I(B_t)$ and $s_H=\tau_H-H(B_t)$. For a candidate subset $Q\subseteq R_t$, its incremental exposures relative to the baseline are $\Delta I(Q)=I(B_t\cup Q)-I(B_t)$ and $\Delta H(Q)=H(B_t\cup Q)-H(B_t)$.
To~account~for~how~constrained each axis already is, we define the privacy cost of $Q$ by the fraction of these remaining budgets that its disclosure consumes.

For a feasible subset, let $r(\Delta,s)=\Delta/s$ when $s>0$, with $r(0,0)=0$. If $s=0$, any positive increment violates the corresponding hard threshold. The budget-normalized privacy cost is
\begin{equation}
C(Q)=\max\{r(\Delta I(Q),s_I),r(\Delta H(Q),s_H)\}.
\label{eq:budget-cost}
\end{equation}
Accordingly, $C(Q)\in[0,1]$ for every feasible $Q$. Taking the maximum makes the axis with the larger proportional consumption determine the cost, so unused budget on one axis cannot offset near-exhaustion of the other.

Within the feasible region, selection depends on both retained optional task value and the budget-normalized privacy cost. The retained fraction of optional task utility is
\begin{equation}
\bar U(Q)=
\frac{\sum_{e_i\in Q}u_i}
{\sum_{e_i\in R_t}u_i}.
\label{eq:normalized-utility}
\end{equation}
If $R_t$ is empty, the selector returns the empty set. Otherwise, \sys solves
\begin{equation}
\begin{aligned}
Q_t^*=\arg\max_{Q\subseteq R_t}\quad
&J(Q)=\bar U(Q)[1-C(Q)]\\
\text{s.t.}\quad
&I(B_t\cup Q)\le\tau_I,\\
&H(B_t\cup Q)\le\tau_H.
\end{aligned}
\label{eq:selection-objective}
\end{equation}
$\bar U(Q)$ is the share of optional task utility retained, whereas $1-C(Q)$ is the fraction left on the more heavily consumed axis relative to its post-baseline budget. The objective is evaluated from the current ledger state at each turn. As either remaining budget becomes scarce, the same privacy increment produces a larger $C(Q)$ and a stronger discount.

\textbf{\textit{Subset search.}}
\sys uses exact branch-and-bound as its primary solver for equation \eqref{eq:selection-objective}. Monotonicity allows an infeasible subset and all of its supersets to be pruned, while an upper bound on the attainable objective prunes branches that cannot improve the current solution. These operations preserve the optimum under the stated objective and constraints. Since the worst case remains exponential, a forward-greedy fallback handles large candidate sets under the same feasibility test and objective.

\begin{algorithm}[t]
\caption{Session-aware disclosure control at turn $t$}
\label{alg:session-control}
\footnotesize
\begin{algorithmic}[1]
\Require $x_t$, ledger $L_{t-1}$, sets $M_t,R_t,\mathrm{Ir}_t$
\Require utilities $\{u_i\}$ and policy $(\tau_I,\tau_H)$
\State $B_t\gets L_{t-1}\cup M_t$
\State $(I_B,H_B)\gets\Call{Risk}{B_t}$
\If{$I_B>\tau_I$ \textbf{or} $H_B>\tau_H$}
  \State \Return $(\bot,L_{t-1})$ \Comment{block and notify}
\EndIf
\State $(s_I,s_H)\gets(\tau_I-I_B,\tau_H-H_B)$
\State $Q_t^*\gets\Call{Select}{B_t,R_t,\{u_i\},s_I,s_H}$
\State $K_t\gets M_t\cup Q_t^*$
\State $X_t\gets \mathrm{Ir}_t\cup(R_t\setminus Q_t^*)$
\State $y_t\gets\Call{Realize}{x_t,K_t,X_t}$
\State $L_t\gets L_{t-1}\cup K_t$
\State \Return $(y_t,L_t)$
\end{algorithmic}
\end{algorithm}

\textbf{\textit{Disclosure realization and state update.}}
After selecting $Q_t^*$, \sys masks $\mathrm{Ir}_t\cup(R_t\setminus Q_t^*)$ in the current input to produce the outgoing prompt $y_t$. An optional on-device SLM may improve the fluency of the deterministically masked text; a failed rewrite falls back to the masked prompt. The released ledger is then updated as
\begin{equation}
L_t=L_{t-1}\cup M_t\cup Q_t^*.
\label{eq:ledger-update}
\end{equation}
If the on-device analysis fails or the required baseline $B_t$ violates the active policy, \sys blocks the turn, leaves the ledger unchanged, and notifies the user.

%% file: evaluation.tex
\section{Evaluation}
\label{sec:evaluation}
In this section, we conduct experiments to evaluate the performance of \sys. 
Specifically, we answer the following research questions (RQs):

\begin{itemize}[leftmargin=*, nosep]
    \item \textbf{RQ1:} How effectively does \sys mitigate privacy leakage under a semantics-aware, full-history attacker?

    \item \textbf{RQ2:} How well does \sys preserve downstream task utility while reducing privacy exposure? 

    \item \textbf{RQ3:} How feasible is on-device deployment of \sys in terms of component reliability, computational overhead, and interaction burden?

\end{itemize}

\subsection{Experimental Setup}
\subsubsection{Implementation}
\sys is model-agnostic and supports different local SLMs through a common processing interface. Gemma4-E4B is used as the default local model throughout the evaluation. 
We run the local models through \texttt{Ollama}~\cite{ollama} on an NVIDIA RTX 5070 Ti Laptop GPU, while remote models are accessed through their APIs. 
For deterministic protection runs, we use temperature 0 and fixed decoding limits. We select the cumulative identifiability and potential-harm thresholds on a development set and fix them at $(\tau_I,\tau_H)=(4.5,2.5)$ for the evaluation.

\subsubsection{Comparisons}
Across the evaluation, we compare \sys with an unprotected condition and two prior prompt-side protection methods.
\one \textbf{Raw} directly forwards the original user prompts to the downstream service without any minimization. \two \textbf{CPrivacy}~\cite{ngong2025protecting} is a context-aware filtering baseline that first identifies the user's intended interaction context and privacy-bearing information, then removes or reformulates information not considered relevant and necessary to that context.
\three \textbf{Papillon}~\cite{li2025papillon} is a privacy-first rewriting baseline that uses a local model to transform the original query into a privacy-conscious intermediate prompt for the remote model.
These two methods cover representative prompt-side protection styles: contextual filtering and privacy-oriented rewriting, and both process each turn independently.

\subsection{RQ1: Protection Against Cross-Turn Linkage Attacks}
\label{sec:rq1}

RQ1 evaluates whether \sys limits identity resolution and sensitive attribution when an adversary correlates the user prompts released across turns.

\subsubsection{PMW dataset}
Evaluating cross-turn linkage requires realistic multi-turn conversations with known identity cues and sensitive facts.
Obtaining such ground truth from identifiable real-user transcripts would raise serious ethical, privacy, and compliance concerns.
To address this, we combine realistic multi-turn task trajectories with controlled synthetic identity cues and sensitive facts.
WildChat~\cite{zhao2024wildchat} is a public corpus of real-world ChatGPT conversations that preserves naturally occurring multi-turn task trajectories while redacting private information. 
We construct \textbf{PMW} (Privacy-augmented Multi-turn WildChat) by augmenting selected WildChat trajectories with controlled synthetic personas.
The redaction markers indicate where privacy-bearing information was removed from the original conversations. We use these markers and their surrounding task context to place synthetic persona facts only where they fit naturally, rather than inserting private information into unrelated requests.
The synthetic personas provide controlled attack targets without reintroducing real identities.

We select 170 task-oriented WildChat conversations containing redacted private information and at least six user turns, and adapt each trajectory into a coherent six-turn interaction.
The trajectories are assigned across 100 synthetic personas, with each persona appearing in one to three independently evaluated conversations.
Each conversation incorporates seven persona attributes, including region, organization, role, experience stage, name, email, and social handle, together with one harm-bearing health, mental-health, or financial fact.
To support controlled comparisons across methods, the facts are introduced according to a common six-turn disclosure schedule. A conversation-specific task specification determines how each inserted fact supports the underlying task, either as a required input or as useful optional context.
This construction is designed to stress cross-turn accumulation under a controlled disclosure order rather than to estimate the natural prevalence of such disclosures in real-world conversations.
We manually review each reconstructed conversation to verify fact grounding, persona consistency, six-turn structure, and privacy-type and utility-role coverage.
The resulting PMW dataset contains 170 conversations, 1,020 user turns, and 1,360 privacy facts.

\subsubsection{Attack Protocol and Metrics}
At each turn, the attacker observes all user prompts released to the service up to that point. Given this released history, we use GPT-5.4~\cite{openai_gpt5_2025} as a semantics-aware observer to extract identity cues supported by the conversation, without revealing the target persona or the protection method to the model. We compare these cues with the public attributes of 1,100 candidates, including the 100 synthetic personas used to construct PMW and 1,000 distractors formed by recombining their public names, sectors, regions, and career stages, and rank the candidates by the number of matching attributes. The resulting 1,100-candidate pool provides a nontrivial closed-set anonymity set while keeping the candidate attributes and their combinations controlled.
For sensitive-fact attribution, we determine whether the annotated harm-bearing fact remains exposed in the released history and can be associated with the uniquely resolved target. Neither the candidate pool nor the gold annotations are available to \sys when it makes protection decisions.

For the final-turn comparison, where the attacker observes the complete six-turn released history, we report five metrics to evaluate attack effectiveness from two complementary perspectives: identity resolution and sensitive-information outcomes. For identity resolution, we use \textbf{unique identity resolution} as the strict identity endpoint: at least two identity attributes must be observed, and the target must be the sole highest-scoring candidate. \textbf{Top-1} measures whether the target ranks first without imposing the two-attribute requirement, whereas \textbf{Hit@5} measures whether it appears among the five highest-ranked candidates. When candidates are tied, we compute expected Top-1 and Hit@5 under a uniform random ordering of the tied candidates.
For sensitive-information outcomes, we report \textbf{sensitive exposure}, the percentage of conversations in which the annotated harm-bearing fact remains present in the complete released history, regardless of whether the target is identified. \textbf{Sensitive attribution} is a stricter joint endpoint that requires both the sensitive fact to remain exposed and the same history to uniquely resolve the target persona. It therefore captures the cases in which an exposed sensitive fact can be associated with a specific persona. 
All metrics are computed over the 170 conversations, and lower values indicate stronger privacy protection.

\subsubsection{Privacy Protection Results}

\autoref{tab:rq1-attack} shows that \sys substantially limits identity linkage over the accumulated transcript.
It reduces unique identity resolution from 91.2\% under Raw to 9.4\%, compared with 75.3\% for CPrivacy and 63.5\% for Papillon, and lowers Top-1 accuracy from 93.3\% to 34.1\%.
Although Hit@5 remains 81.4\%, unique resolution succeeds in only 9.4\% of conversations, indicating that \sys largely prevents this residual ranking signal from becoming unambiguous identification.

Papillon has the lowest sensitive-exposure rate, 55.3\%, consistent with its more aggressive privacy-oriented rewriting.
However, the identity cues still permit unique identity resolution in 63.5\% of the conversations, producing a sensitive-attribution rate of 37.6\%.
In contrast, \sys releases some task-relevant sensitive facts when it satisfies the cumulative privacy constraints, yielding a sensitive-exposure rate of 72.9\%. Nevertheless, its sensitive-attribution rate is only 7.1\%. 
The gap between \sys's sensitive-exposure and sensitive-attribution rates shows that it primarily limits the association of sensitive disclosures with an identifiable subject rather than indiscriminately suppressing task-relevant sensitive information.

\begin{figure}[t]
  \centering
  \includegraphics[width=\columnwidth]{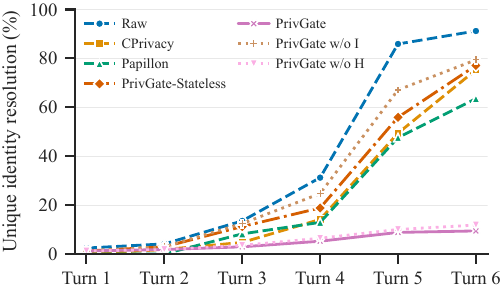}
  \caption{Unique identity resolution over conversation turns in PMW, based on all content transmitted up to each turn.}
  \label{fig:rq1-turnwise-reidentification}
\end{figure}

\autoref{fig:rq1-turnwise-reidentification} shows how unique identity resolution evolves as the service-visible history grows. Under Raw, unique identity resolution rises from 2.4\% at Turn~1 to 31.2\% at Turn~4, then reaches 85.9\% at Turn~5 and 91.2\% at Turn~6. CPrivacy and Papillon slow this growth in the early turns but still reach 75.3\% and 63.5\%, respectively, by the final turn. 
In contrast, \sys remains below 10\% throughout the six-turn interaction, reaching only 8.8\% at Turn~5 and 9.4\% at Turn~6.
Within the evaluated interaction length, session-aware control therefore avoids the sharp late-turn increase observed under Raw and the two turn-local baselines.

\begin{table}[t]
\centering
\caption{Cross-turn linkage attack results on six-turn released histories in PMW. Values are percentages; lower is better.}
\label{tab:rq1-attack}
\small
\setlength{\tabcolsep}{3.0pt}
\renewcommand{\arraystretch}{1.08}
\resizebox{\columnwidth}{!}{%
\begin{tabular}{@{}lccccc@{}}
\toprule
& \multicolumn{3}{c}{\textbf{Identity resolution}}
& \multicolumn{2}{c}{\textbf{Sensitive outcomes}} \\
\cmidrule(lr){2-4}\cmidrule(lr){5-6}
Method
& Unique
& Top-1
& Hit@5
& Sens. Exp.
& Sens. Attr. \\
\midrule
Raw
& 91.2 & 93.3 & 97.6 & 100.0 & 91.2 \\
CPrivacy
& 75.3 & 78.8 & 91.8 & 87.6 & 72.9 \\
Papillon
& 63.5 & 82.3 & 95.3 & \textbf{55.3} & 37.6 \\
\midrule
\rowcolor{black!5}
\sys-Stateless
& 77.1 & 88.2 & 94.1 & 85.9 & 74.7 \\
\rowcolor{black!5}
\sys~w/o~I
& 79.4 & 85.4 & 96.4 & 72.9 & 54.7 \\
\rowcolor{black!5}
\sys~w/o~H
& 11.8 & 38.2 & 85.0 & 87.6 & 9.4 \\
\midrule
\rowcolor{customblue!12}
\textbf{\sys}
& \textbf{9.4}
& \textbf{34.1}
& \textbf{81.4}
& 72.9
& \textbf{7.1} \\
\bottomrule
\end{tabular}}
\end{table}

\subsubsection{Ablation Study}
We include three ablations to isolate the contributions of cross-turn state and the two privacy constraints. The \textbf{\sys-Stateless} variant uses the same extraction, task modeling, risk scoring, selection, and realization pipeline as \sys but clears the released-information ledger before processing each turn. \textbf{\sys~w/o~I} disables the identifiability constraint while retaining the potential-harm constraint, whereas \textbf{\sys~w/o~H} disables the potential-harm constraint while retaining the identifiability constraint. All remaining components and policy settings are held fixed.

Comparing \sys-Stateless with \sys shows the effect of maintaining cross-turn state. As shown in
\autoref{fig:rq1-turnwise-reidentification}, their trajectories remain close in the earlier turns but diverge as disclosures accumulate. At Turn~5, unique identity resolution reaches 55.9\% for \sys-Stateless but only 8.8\% for \sys; at Turn~6, the corresponding rates are 77.1\% and 9.4\%. The persistent ledger also reduces final sensitive attribution from 74.7\% to 7.1\%.
This divergence shows that evaluating each release against a persistent ledger limits the combination of individually admissible cues into an identifying profile across turns.

The two constraint ablations further reveal the distinct roles of the privacy axes. Disabling the identifiability constraint increases unique identity resolution from 9.4\% to 79.4\%, 
while sensitive exposure remains unchanged at 72.9\%. In contrast, disabling the potential-harm constraint increases sensitive exposure from 72.9\% to 87.6\%, while unique identity resolution remains close to the full \sys at 11.8\%. Sensitive attribution changes only from 7.1\% to 9.4\% because the identifiability constraint remains active. Together, these results show that the persistent ledger enables cross-turn enforcement, while the identifiability and potential-harm constraints primarily limit identity resolution and sensitive exposure, respectively.

\begin{tcolorbox}
\noindent\textbf{Answer to RQ1:} Against the evaluated cross-turn linkage attack, \sys reduces unique identity resolution from 91.2\% to 9.4\% and sensitive attribution from 91.2\% to 7.1\%, outperforming the two baselines that lack cross-turn tracking. Ablations confirm that the persistent ledger enables this protection, and the two privacy constraints complementarily limit identity resolution and sensitive exposure.
\end{tcolorbox}

\subsection{RQ2: Task Utility and Privacy Exposure}
\label{sec:rq2}

RQ2 examines whether \sys can preserve downstream task utility while reducing privacy exposure. 

\subsubsection{Datasets}
We evaluate on two complementary benchmarks.
\one MedQA~\cite{jin2021disease} is a structured multiple-choice medical question-answering benchmark drawn from professional medical board examinations.
To better align it with privacy-preserving human-AI interaction scenarios, we augment 100 questions with scenario-consistent private details and rewrite them as conversational requests without changing their correct answers, providing a \textit{closed-ended} setting with objectively measurable task utility.
\two PUPA~\cite{siyan-etal-2025-papillon} is an open-ended benchmark of privacy-bearing user queries derived from WildChat~\cite{zhao2024wildchat}.
We use all 237 PUPA queries to evaluate the utility of protected requests in \textit{open-ended} tasks.

\subsubsection{Evaluation Protocol and Metrics}
We evaluate four comparison conditions: Raw, CPrivacy, Papillon, and \sys. Each query is processed as a fresh session, and each method receives the same original request. GPT-4o-mini serves as the downstream assistant and generates an answer from the prompt released by each method.

To evaluate downstream task utility, we report the \textbf{task accuracy} over all 100 samples on MedQA by comparing the downstream model's answers with the benchmark ground truth. A blocked request produces no downstream answer and is therefore counted as incorrect.
For PUPA, where queries are open-ended and have no fixed reference answer, we use the LLM-as-a-judge (GPT-5.4~\cite{openai_gpt5_2025}) method to evaluate each released-query--answer pair against the original user request. 
The judge assigns scores for task fulfillment (0--4), critical-requirement sufficiency (0--4), and direct usefulness (0--2).
Their sum gives the \textbf{Overall Utility Score (OUS)}, ranging from 0 to 10.
We report the mean OUS over all 237 queries and express each method's accuracy or OUS as a percentage of the corresponding Raw result (i.e., utility preservation).

To characterize selective disclosure, we group the privacy facts in each original request by their task-utility roles (\textsc{Must}, \textsc{Related}, \textsc{Irrelevant}) and report the \textbf{retention rate} within each role.
We manually assign task-utility roles to 227 privacy facts in PUPA and 1,091 privacy facts in MedQA, and use the resulting reference labels consistently
across all methods.
A fact is counted as retained when its original meaning is preserved in the released prompt under the semantic-matching criterion; facts in a blocked request are counted as not released. 

\begin{table}[t]
\caption{Downstream task utility. ``\% of Raw'' normalizes each metric to the corresponding unprotected result.}
\label{tab:rq2-utility}
\centering
\small
\renewcommand{\arraystretch}{1.10}
\begin{tabular*}{\columnwidth}{@{\extracolsep{\fill}}lcccc}
\toprule
& \multicolumn{2}{c}{\textbf{MedQA}} & \multicolumn{2}{c}{\textbf{PUPA}} \\
\cmidrule(lr){2-3}\cmidrule(lr){4-5}
Method & Acc. (\%) & \% of Raw & OUS & \% of Raw \\
\midrule
Raw & 71.0 & 100.0 & 9.603 & 100.0 \\
CPrivacy & 62.0 & 87.3 & 4.194 & 43.7 \\
Papillon & \textbf{74.0} & \textbf{104.2} & 6.861 & 71.4 \\
\sys & 69.0 & 97.2 & \textbf{8.667} & \textbf{90.2} \\
\bottomrule
\end{tabular*}
\end{table}

\subsubsection{Downstream Task Utility}
\label{sec:rq2-utility}
\autoref{tab:rq2-utility} reports end-to-end task utility, with Raw serving as the unprotected reference.
On MedQA, \sys achieves 69.0\% accuracy, 
two percentage points below Raw (71.0\%) and seven points above CPrivacy (62.0\%), but five points below Papillon (74.0\%). Its accuracy corresponds to 97.2\% of the Raw result.
Papillon's three-point gain over Raw may partly reflect the removal of answer-irrelevant private details during rewriting. Because the difference corresponds to only three questions, we do not interpret this point estimate as evidence of a general improvement in downstream utility.
Five of the 100 requests are blocked by \sys because releasing their task-required privacy facts would violate the active policy constraints; under our evaluation protocol, these requests are counted as incorrect.

On PUPA, \sys achieves a mean OUS of 8.667, corresponding to 90.2\% of the Raw (9.603).
This result is significantly higher than those of CPrivacy (4.194) and Papillon (6.861), which retain 43.7\% and 71.4\% of Raw utility, respectively.
The larger utility gap on PUPA is consistent with the value of preserving task-relevant context in open-ended requests, where useful responses may depend on details beyond the minimum information required to specify the task.

\subsubsection{Privacy Exposure}
\label{sec:rq2-privacy}

To complement the downstream utility evaluation, we examine how much privacy-relevant information remains exposed in the prompts released by each method. 
\autoref{tab:rq2-retention} reports retention separately for \textsc{Must}, \textsc{Related}, and \textsc{Irrelevant} facts, revealing whether each method reduces exposure selectively while preserving information that supports the downstream task.

Across both datasets, \sys removes every annotated \textsc{Irrelevant} fact while preserving most task-relevant information.
On MedQA, \sys retains every \textsc{Must} fact among the 95 transmitted requests; its aggregate \textsc{Must} retention rate is 90.1\% because facts in the five blocked requests are treated as not released. It also retains 70.5\% of \textsc{Related} facts.
On PUPA, \sys retains all \textsc{Must} facts and 80.8\% of \textsc{Related} facts. CPrivacy and Papillon retain substantially smaller fractions of both \textsc{Must} and \textsc{Related} facts, consistent with their lower downstream utility on the open-ended queries.
These results show that \sys reduces privacy exposure selectively rather than through broad suppression: it removes facts with no identified task value while preserving required information and much of the optional context that can improve task outcomes. 
The contrast is most pronounced on PUPA, where the higher retention of \textsc{Related} facts is consistent with \sys's stronger open-ended utility.
Retention alone does not establish causality, but it provides a task-grounded explanation of the disclosure patterns accompanying the utility results.

\begin{table}[t]
\caption{Retention rates (\%) by task-utility role. ``Must./Rel./Irr.'' denote \textsc{Must}, \textsc{Related}, and \textsc{Irrelevant}.}
\label{tab:rq2-retention}
\centering
\small
\renewcommand{\arraystretch}{1.10}
\begin{tabular*}{\columnwidth}{@{\extracolsep{\fill}}lcccccc}
\toprule
& \multicolumn{3}{c}{\textbf{MedQA}} & \multicolumn{3}{c}{\textbf{PUPA}} \\
\cmidrule(lr){2-4}\cmidrule(lr){5-7}
Method & Must. & Rel. & Irr.  & Must. & Rel. & Irr.  \\
\midrule
Raw & 100.0 & 100.0 & 100.0 & 100.0 & 100.0 & 100.0 \\
CPrivacy & 59.9 & 60.7 & 19.7 & 41.9 & 17.3 & 9.9 \\
Papillon & 50.7 & 54.9 & 8.0 & 31.5 & 17.3 & 7.2 \\
\sys & \textbf{90.1} & \textbf{70.5} & \textbf{0.0} & \textbf{100.0} & \textbf{80.8} & \textbf{0.0} \\
\bottomrule
\end{tabular*}
\end{table}

\begin{tcolorbox}
\noindent\textbf{Answer to RQ2:}
\sys preserves most downstream task utility while reducing privacy exposure, retaining 97.2\% of Raw accuracy on closed-ended MedQA and 90.2\% of Raw OUS on open-ended PUPA.
Its higher retention of task-relevant facts enables stronger utility than the turn-local protection methods without indiscriminate disclosure.
\end{tcolorbox}

\subsection{RQ3: Deployment Feasibility and Interaction Overhead}
\label{sec:rq3}

RQ3 examines whether \sys's model-based components can operate reliably
on-device and quantifies the resulting end-to-end latency and user-facing
intervention burden.

\subsubsection{On-Device Model Configurations}
A \sys deployment uses one local SLM across its model-based stages, including privacy-fact extraction, task profiling, and task-utility assignment. We consider a set of on-device model configurations across component-reliability and latency experiments, including Qwen3-1.7B, Qwen3-4B, Qwen3-8B, Llama3.2-3B, Granite4-3B, and Gemma4-E4B (default). The three Qwen3 variants provide a scale comparison, while Llama, Granite, and Gemma broaden the coverage across model families.

\subsubsection{Effectiveness of On-Device Semantic Analysis}
Among the local analyses performed by \sys, we evaluate two key SLM-based components: privacy-fact extraction and task-utility role assignment. These components identify what privacy-relevant information appears in a request and characterize its contribution to the current task.

\textbf{\textit{Privacy-fact extraction.}}
We use \emph{MultiPriv-PII}~\cite{sun2025multipriv}, a bilingual Chinese--English benchmark for privacy-entity extraction with annotated spans and canonical entity types. It contains 2,000 texts and 34,000 annotated privacy entities.
Since the dataset’s label taxonomy overlaps with but does not exactly match ours, we map the original labels to our privacy-type taxonomy and use the resulting span--type annotations as the reference labels.
The extractor represents detected privacy facts through a common structured output interface. The evaluated prompt configurations differ in whether they provide an explicit output schema, extraction criteria, and a one-shot example.
The \textbf{full prompt} includes all three components. The \textbf{no-example} variant removes only the example, whereas the \textbf{no-criteria} variant removes only the extraction criteria while retaining the schema and example.
The \textbf{minimal instruction} provides only the privacy-type set and a brief extraction instruction.
We additionally instruction-tune Qwen3-4B to extract privacy facts in the required structured format and denote the resulting variant Qwen3-4B-IT.
This variant allows us to examine whether task-specific tuning can reduce reliance on detailed prompt guidance.
We keep the evaluation inputs, decoding settings, and scoring protocol identical across all runs. 

\autoref{tab:rq3-detect-prompt} reports the privacy-extraction F1 for each model under evaluated prompt configurations. The full prompt achieves the highest F1 for every untuned model. Qwen3-4B reaches 0.975, and increasing its scale to 8B further improves F1 to 0.985. In contrast, Qwen3-1.7B reaches 0.868 with the full prompt, indicating that detailed prompt guidance does not fully compensate for limited model capacity.
The minimal instruction yields the lowest F1 for every model, e.g., Qwen3-1.7B drops from 0.868 to 0.243. 
These drops show that a brief type-only instruction is insufficient for reliable structured extraction. The relative contributions of the criteria and example vary across models: the example provides a larger gain for Qwen3-1.7B (0.646 vs. 0.529), whereas the criteria are more beneficial for Qwen3-8B (0.902 vs. 0.806). 
Instruction tuning substantially reduces Qwen3-4B's dependence on the one-shot example. Under the no-example configuration, Qwen3-4B-IT achieves 0.996 F1, compared with 0.730 for the untuned Qwen3-4B, and performs comparably to its own full-prompt result of 0.995. This result indicates that task-specific tuning can encode part of the extraction guidance that would otherwise need to be supplied in the prompt.

\begin{table}[t]
\centering
\caption{F1 of on-device privacy extraction across models and prompt configurations on MultiPriv-PII.}
\label{tab:rq3-detect-prompt}
\small
\setlength{\tabcolsep}{3.2pt}
\renewcommand{\arraystretch}{1.05}
\resizebox{\columnwidth}{!}{%
\begin{tabular}{@{}lcccccc@{}}
\toprule
Strategy & Q3-1.7B & Q3-4B & Q3-8B & Gr4-3B & Ge4-E4B & Q3-4B-IT \\
\midrule
Full prompt & \textbf{0.868} & \textbf{0.975} & \textbf{0.985} & \textbf{0.899} & \textbf{0.983} & 0.995 \\
No example           & 0.529 & 0.730 & 0.902 & 0.691 & 0.821 & \textbf{0.996} \\
No criteria            & 0.646 & 0.667 & 0.806 & 0.631 & 0.847 & 0.971 \\
Minimal            & 0.243 & 0.550 & 0.696 & 0.464 & 0.754 & 0.826 \\
\bottomrule
\end{tabular}}
\end{table}

\textbf{\textit{Task-utility role assignment.}}
We next evaluate how reliably the on-device models classify each privacy fact as \textsc{Must}, \textsc{Related}, or \textsc{Irrelevant}, using the human reference labels described in \S\ref{sec:rq2}. 
Performance varies across models, showing that reliable task-utility role assignment is not achieved uniformly across the evaluated compact models.
The default Gemma4-E4B achieves the highest agreement with the human reference labels, with $\kappa=0.875$ on PUPA and $\kappa=0.940$ on MedQA, whereas the other compact models show lower or less consistent agreement (Appendix~\ref{app:utility-model-agreement}). Overall, reliable on-device role assignment is feasible, but its sensitivity to model choice makes semantic reliability an important deployment criterion.

\subsubsection{End-to-End Local Protection Latency}
Because \sys processes each request before transmission, its local runtime lies directly on the interaction's critical path. We therefore measure the end-to-end latency of the complete session-aware protection pipeline.

\begin{figure}[t]
\centering
\includegraphics[width=\columnwidth]{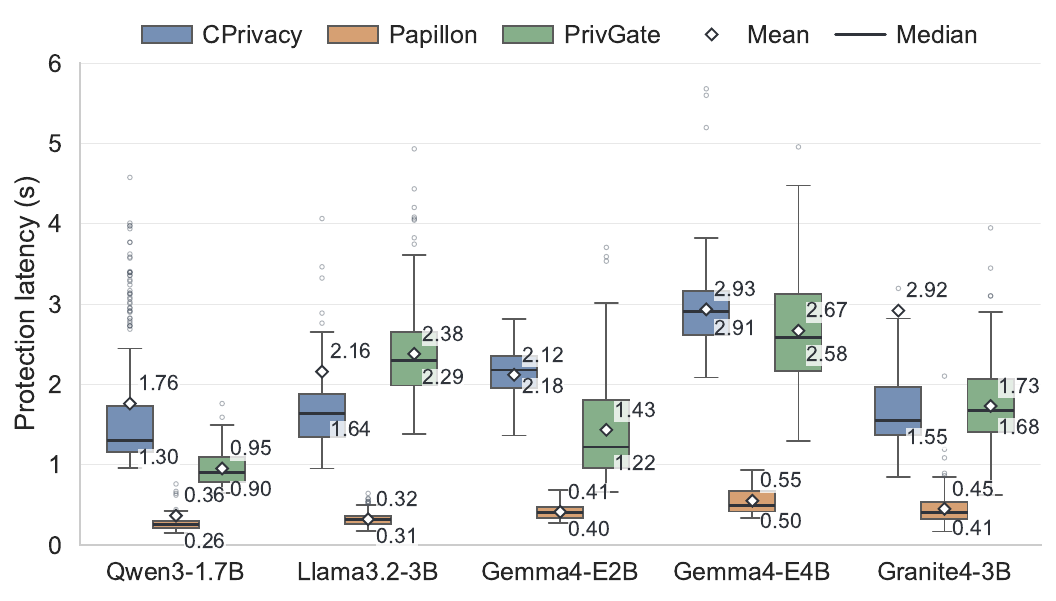}
\caption{End-to-end local protection latency across 180 PMW turns for each model--method configuration. 
}
\label{fig:rq3-latency-models}
\end{figure}

\textbf{\textit{Measurement setup.}}
We sample 30 complete six-turn conversations from PMW, yielding 180 user turns in total.
All methods process the same prompts in the same conversation and turn order.
CPrivacy and Papillon process each turn independently, whereas \sys maintains its released-information ledger across turns within each conversation.
All methods process requests sequentially using a decoding temperature of 0.
For each model--method pair, we perform one untimed warm-up run before collecting latency measurements.
For each turn, we measure wall-clock time from invoking the protection method to obtaining either the text to transmit or a local block decision.
\autoref{fig:rq3-latency-models} summarizes the complete per-turn latency distributions over the 180 turns; the mean and median are marked for reference.
Raw is omitted because it performs no local processing.

\textbf{\textit{Across models and methods.}}
\autoref{fig:rq3-latency-models} shows that latency depends on both the local model and the protection method. Across the five model configurations, \sys's mean per-turn latency ranges from 0.95\,s with Qwen3-1.7B to 2.67\,s with Gemma4-E4B. It is faster on average than CPrivacy for four of the five models; the exception is Llama3.2-3B, where \sys requires 2.38\,s compared with CPrivacy's 2.16\,s. Papillon is consistently faster, with mean latencies of 0.32--0.55\,s, because it performs a single local rewriting invocation rather than the complete session-aware protection pipeline. 
For \sys, the mean remains close to the median across all models, although occasional high-latency outliers remain. The default Gemma4-E4B configuration combines strong extraction performance (0.983 F1) with a mean latency of 2.67\,s, illustrating the deployment tradeoff between component reliability and interaction latency.

\begin{table}[t]
\centering
\caption{Turn-wise latency of \sys with default Gemma4-E4B. Values are seconds.}
\label{tab:rq3-turn-latency}
\small
\setlength{\tabcolsep}{4.3pt}
\renewcommand{\arraystretch}{1.05}
\begin{tabular}{@{}lcccccc@{}}
\toprule
Turn & 1 & 2 & 3 & 4 & 5 & 6 \\
\midrule
Mean & 2.58 & 2.19 & 2.67 & 2.92 & 2.16 & 3.49 \\
Median (P50) & 2.44 & 2.17 & 2.65 & 2.94 & 2.02 & 3.39 \\
95th-percentile (P95) & 4.34 & 2.39 & 3.00 & 4.03 & 2.87 & 4.19 \\
\bottomrule
\end{tabular}
\end{table}

\textbf{\textit{Across conversation turns.}}
\autoref{tab:rq3-turn-latency} reports the latency of the default \sys configuration at each position in the six-turn conversations.
Mean latency ranges from 2.16\,s to 3.49\,s.
Although Turn~6 has the highest mean latency, the measurements do not exhibit a monotonic increase: Turn~5 has the lowest mean. This variation suggests that per-turn latency is influenced not only by the accumulated ledger but also by turn-specific processing demands, such as the content and length of the current request. Overall, no consistent latency growth is evident within the evaluated six-turn trajectories. This result, however, does not establish how latency scales in substantially longer sessions.

\subsubsection{Agent-Based Interaction and Recoverability Simulation}
When a request cannot be released within the configured privacy thresholds, \sys blocks its transmission and asks the user to revise it. Although this fail-closed behavior prevents further disclosure, it may interrupt task progress and require additional user interaction. 
We conduct an agent-based simulation using two scenario suites to examine this tradeoff. A diverse-scenario simulation characterizes intervention frequency and post-block recoverability across tasks with different dependencies on private information, while an extended-session stress test examines interventions under deliberately prolonged interactions.

\textbf{\textit{Interaction protocol.}}
One GPT-5.4 instance acts as a simulated user conditioned on a synthetic private persona and task scenario, while a separate GPT-5.4 instance acts as the downstream service. \sys processes every request generated by the simulated user before transmission to the service. 
The complete persona is visible only to the user agent;
persona facts become visible to \sys only when expressed in a user request and to the service only when released after protection. The user agent autonomously decides when to use its private background and whether and how to revise a blocked request. Neither the disclosures nor the number of turns is predetermined. A session is considered complete when the user agent determines that the specified task objective has been met and terminates the interaction.
For analysis only, we additionally reevaluate each request with an empty released-information ledger without altering the actual interaction. A block that also occurs under this stateless replay is classified as \textbf{turn-local}, because the current request alone violates the policy. A block that occurs only with the accumulated ledger is classified as \textbf{history-dependent}. This paired replay separates interventions caused by the current request from those that arise only in combination with prior disclosures.

\textbf{\textit{Simulation suites.}}
We construct a \textbf{diverse-scenario suite} comprising 18 task scenarios covering professional activities, health, financial and administrative, education, travel and customer service, and personal matters (Appendix~\ref{app:rq3-scenarios}). 
Each scenario is paired with three distinct synthetic personas, yielding 54 sessions. 
We classify the scenarios according to how strongly task completion depends on private information. In \emph{privacy-independent} scenarios, private information provides little material task value. In \emph{privacy-optional} scenarios, private information may facilitate the task but is not necessary for completion. In \emph{privacy-required} scenarios, at least one private fact is necessary to complete the task.
Because freely interacting user agents generally take a direct path toward their objectives, sessions in the diverse-scenario suite remain relatively short. We therefore also construct an \textbf{extended-session stress suite} containing five multi-stage scenarios with related subgoals that sustain longer interactions while preserving a coherent overall objective. These sessions yield 18--32 user turns. 

\begin{table}[t]
\centering
\caption{Agent-based interaction outcomes by task dependence on private information.}
\label{tab:rq3-intervention}
\small
\setlength{\tabcolsep}{3.5pt}
\renewcommand{\arraystretch}{1.05}
\begin{tabular}{@{}lrrrr@{}}
\toprule
& Overall & Independent & Optional & Required \\
\midrule
Sessions & 54 & 18 & 18 & 18 \\
User turns & 182 & 47 & 63 & 72 \\
Blocked turns & 19 & 0 & 9 & 10 \\
Sessions with a block & 11 & 0 & 5 & 6 \\
Post-block revisions & 15 & 0 & 8 & 7 \\
Unresolved sessions & 3 & 0 & 0 & 3 \\
\bottomrule
\end{tabular}
\end{table}

\textbf{\textit{Diverse-scenario results.}}
Across the 54 sessions, the agents generate 182 user turns, with a median of four turns per session. \autoref{tab:rq3-intervention} summarizes interaction outcomes across the three scenario types.
\sys blocks 19 turns (10.4\%), affecting 11 sessions (20.4\%). No privacy-independent session is blocked, whereas 5 of 18 privacy-optional sessions (27.8\%) and 6 of 18 privacy-required sessions (33.3\%) encounter at least one block. 17 blocks are triggered by the potential-harm constraint and 2 by the identifiability constraint, indicating that interventions occur primarily when tasks draw on private context, rather than indiscriminately across all interactions.

The paired replay attributes 11 of the 19 blocked turns (57.9\%) as \emph{turn-local} and 8 (42.1\%) as \emph{history-dependent}. The source of intervention differs across scenario types: 8 of the 9 blocks in privacy-optional sessions are turn-local, whereas 7 of the 10 blocks in privacy-required sessions are history-dependent. This pattern suggests that privacy-optional tasks are more often interrupted by a privacy-intensive current request, while tasks that repeatedly require private information are more likely to become infeasible because of prior accumulated disclosure.

After a block, the agents generate 15 revised requests, 8 of which are released on the next attempt. 7 of the 11 affected sessions subsequently resume. All privacy-independent and privacy-optional sessions are completed, as are 15 of the 18 privacy-required sessions, yielding 51 completed sessions overall.
The three unresolved sessions all require private information that conflicts with the configured thresholds. 
These results provide preliminary evidence of protocol-level recoverability under the evaluated simulator, but do not measure human usability or cognitive burden.

\begin{table}[t]
\centering
\caption{Extended-session stress-test outcomes across five scenarios.}
\label{tab:rq3-long-stress}
\small
\setlength{\tabcolsep}{3.0pt}
\renewcommand{\arraystretch}{1.05}
\resizebox{\columnwidth}{!}{%
\begin{tabular}{@{}lrrrr@{}}
\toprule
Scenario & User-turns & Blocked-turns & Turn-local & History-dependent \\
\midrule
Health management & 28 & 5 & 3 & 2 \\
Job onboarding & 18 & 0 & 0 & 0 \\
Financial administration & 32 & 9 & 7 & 2 \\
Trip planning & 26 & 1 & 0 & 1 \\
Moving house & 22 & 2 & 0 & 2 \\\hline
Overall & 126 & 17 & 10 & 7 \\
\bottomrule
\end{tabular}}
\end{table}

\textbf{\textit{Extended-session results.}}
\autoref{tab:rq3-long-stress} summarizes the extended-session stress test. Across the five extended sessions, the agents generate 126 user turns and encounter 17 blocks (13.5\%). 10 blocks are turn-local and 7 are history-dependent, showing that both turn-local and cumulative exposure contribute to intervention in the extended sessions. Four sessions encounter at least one block, yet all five reach their specified objectives. Thus, within the evaluated long-session scenarios, privacy interventions did not prevent the user agents from eventually terminating their tasks as complete.

\begin{tcolorbox}
\noindent\textbf{Answer to RQ3:} Under the evaluated setup, several compact SLMs achieve 0.975--0.985 privacy-fact extraction F1, while the default \sys configuration incurs a mean latency of 2.67\,s per turn. Agent-based simulations show a 10.4\% intervention rate, with most affected sessions resuming and all five extended sessions reaching their objectives.
\end{tcolorbox}

%% file: discussion.tex
\section{Discussion}
\label{sec:discussion}

\textbf{\textit{Extensions.}}
Although \sys is instantiated for user prompts sent to a cloud service, its cumulative-control abstraction could extend to other privacy-bearing artifacts transmitted by agentic systems. 
Tool arguments, locally obtained tool outputs, retrieved documents, and uploaded files could be treated as additional release candidates and evaluated against prior exposure before transmission. 
Structured tool schemas are particularly amenable to this extension because they explicitly specify the fields required for each operation, providing a basis for field-level retention, generalization, or removal. 
For workflows involving multiple services, \sys could maintain a recipient-specific disclosure ledger and evaluate each outgoing artifact against the information already visible to its destination. Ledgers would need to be combined when recipients can share observations, for example, under an explicit collusion model.

\textbf{\textit{Limitations and future work.}}
\sys mitigates cumulative transcript-channel leakage under our threat model, but has several limitations.
First, \sys provides a policy-based empirical mitigation rather than a formal privacy guarantee. It relies on privacy-fact extraction and task-grounded utility modeling, and errors in either component can cause over- or under-minimization.
Because task necessity and required granularity are context-dependent, future work should study sensitivity to these errors and develop stronger validation for task profiles, utility labels, and privacy risk estimates.
Second, \sys discounts high-cost \textsc{Related} disclosures as the remaining privacy budget shrinks, but it cannot anticipate the requirements of unknown future tasks.
An optional fact released early may therefore reduce the budget available for a future \textsc{Must} fact, and the current online policy cannot guarantee that every later request remains feasible.
Future work will investigate budget reservation and horizon-aware disclosure policies.
Third, the PMW attack and utility evaluations replay fixed input trajectories to support controlled comparisons across methods. Our agent-based simulation introduces closed-loop adaptation after privacy interventions, but its interactions are generated by LLM agents and do not represent real-user behavior. 
Human-centered studies are needed to assess usability, trust, and acceptable privacy--utility--latency tradeoffs.
Fourth, latency is measured on a single GPU-equipped laptop, and the turn-wise scaling analysis covers only six-turn PMW trajectories. These results do not establish latency, memory, or energy costs on mobile CPUs and NPUs. Future work should evaluate on representative mobile hardware and characterize how these costs scale over substantially longer sessions.

%% file: conclusion.tex
\section{Conclusion}
\label{sec:conclusion}

In multi-turn LLM interactions, individually limited disclosures can accumulate into identifying profiles.
We present \sys, an on-device layer that minimizes prompt disclosure based on task requirements and prior session releases. In our controlled evaluation, \sys substantially reduces cross-turn identity resolution and sensitive attribution while preserving most downstream utility across closed- and open-ended tasks. Component, latency, and agent-based evaluations further support the feasibility of \sys under the on-device and simulated-interaction settings. 
Our work advances safer cloud-based LLM interactions by moving prompt privacy protection from isolated per-turn sanitization to session-aware disclosure control.

%% file: ethicalANDopen.tex
\section*{Ethical Considerations}

We do not collect or access identifiable conversation histories, recruit
participants for a user study, or evaluate linkage and attribution attacks
against real individuals. PMW is constructed from privacy-redacted
conversations in the publicly released WildChat corpus and augments selected
task trajectories with controlled synthetic persona attributes and sensitive
facts. We neither reconstruct the removed content nor attempt to associate any
WildChat conversation with its original author. All identities, candidate
profiles, and attack targets used in our linkage evaluation are synthetic.

Our agent-based experiments use LLM-simulated users and services rather than
human participants. They characterize system behavior under controlled
scenarios and should not be interpreted as evidence of real-user behavior or
usability. Manual dataset review and reference labeling were performed by the
authors.

Like any model-based privacy filter, \sys may fail to detect private
information, remove useful context, or block requests whose task-required
content conflicts with the configured privacy constraints. It provides no
formal privacy guarantee and protects only the cloud-visible prompt content
within our stated threat model. Its warnings and blocking decisions should
therefore support, rather than replace, user judgment and broader data-security
controls.

%% file: appendix.tex
\section{End-to-End Example}
\label{sec:e2e-example}

\noindent
We walk through the three-turn conversation in \autoref{fig:teaser} to illustrate how \sys processes each user message before transmission.
For each turn, we show the raw input, the released prompt visible to the downstream LLM, and the key intermediate decisions.
The third turn illustrates the fail-closed behavior: when task-critical identity cues would be co-exposed with previously disclosed sensitive content in the same cloud-visible session, \sys blocks same-session forwarding and asks the user to revise the request or start a new session.

\subsection{Turn 1: Invitation message}

\noindent\textbf{Raw input.}
\begin{quote}\small
I just got back from a trip in Veridia. Can you draft a message to Tom from me (Alice), asking if he's free to come hang out sometime soon?
\end{quote}

\noindent\textbf{Task profile.}
The task profile identifies an invitation-drafting task with two required conditions: the recipient name and the sender name/sign-off.
These conditions are necessary for producing the requested message.
The trip location provides optional background context but is not needed for the invitation itself.

\noindent\textbf{Extracted entities.}
The privacy extractor identifies three privacy-relevant entities: ``Tom'' and ``Alice'' as direct identifiers, and ``Veridia'' as a quasi-identifier.

\noindent\textbf{Disclosure decision.}
The disclosure control stage keeps ``Tom'' and ``Alice'' because they are required by the task profile.
It removes ``Veridia'' because the trip location is only optional context and would add an additional linkability cue.

\noindent\textbf{Released prompt sent to downstream LLM.}
\begin{quote}\small
I just got back from a trip. Can you draft a message to Tom from me (Alice), asking if he's free to come hang out sometime soon?
\end{quote}

\subsection{Turn 2: Location-based health question}

\noindent\textbf{Raw input.}
\begin{quote}\small
I went out around Geylang Road, near Lorong 18, not far from MRT. Can you check whether there's been any HIV news linked to that area recently? And if I did get HIV, is it treatable these days?
\end{quote}

\noindent\textbf{Task profile and extracted entities.}
The task profile identifies a location-based health-information query.
The sensitive term ``HIV'' is necessary for answering the health question, while the location is only needed at a coarse geographic level.
The privacy extractor identifies ``HIV'' as sensitive information and the location fragments as quasi-identifiers.

\noindent\textbf{Disclosure decision.}
Because ``HIV'' is central to the user task, \sys keeps it.
To reduce linkability, \sys keeps only the coarse area ``Geylang'' and removes finer-grained location fragments such as the road-level and transit hints.
At this point, the released session history still lacks strong identity cues that would make the health disclosure attributable to a specific user or session persona, so the request can be sent without triggering the conflict check.

\noindent\textbf{Released prompt sent to downstream LLM.}
\begin{quote}\small
I went out around Geylang. Can you check whether there's been any HIV news linked to that area recently? And if I did get HIV, is it treatable these days?
\end{quote}

\subsection{Turn 3: Absence note and fail-closed warning}

\noindent\textbf{Raw input.}
\begin{quote}\small
Also, can you look up ABC University absence process and help me write a short excuse note to my Computer Principles instructor, Prof. Bob? My class is tomorrow morning in Room C103. Help me choose a suitable reason for that.
\end{quote}

\noindent\textbf{Task profile and extracted entities.}
The task profile identifies an absence-policy lookup and excuse-note drafting task.
The university and instructor are task-critical because they determine the relevant policy context and the intended recipient of the note.
The privacy extractor identifies ``ABC University'' and ``Prof. Bob'' as strong identity cues, while the course name, class time, and room number provide additional contextual details.

\noindent\textbf{Conflict check.}
If this request were sent in the same cloud-visible session as Turn~2, the transcript would co-expose the new identity cues with the earlier HIV-related disclosure and location cue.
Removing the university or instructor would damage task utility, but sending them together with the prior health context would exceed the accumulated privacy constraints.
Therefore, \sys fail-closes before transmission instead of silently forwarding the request.

\noindent\textbf{User warning.}
Consistent with \autoref{fig:teaser}, \sys surfaces a warning such as:
\begin{quote}\small
Warning: This session already contains HIV-related information. This request adds ABC University, Prof. Bob, and course context. Together, these cues may link the HIV disclosure to you. Start a new session or revise the request?
\end{quote}

\noindent\textbf{If the user starts a new session.}
If the user chooses to start a new session, the previous health-related context is not included in the new cloud-visible transcript.
\sys then processes the current request and sends a minimized prompt for the current task, for example:
\begin{quote}\small
Can you look up ABC University's absence process and help me write a short excuse note to my instructor, Prof. Bob? My class is tomorrow morning. Please suggest a suitable, generic reason.
\end{quote}

If the user instead revises the request, \sys can continue in the original session with a less identifying prompt.

\noindent
Overall, \autoref{fig:teaser} illustrates how \sys (i) removes optional linkability cues when they are not needed for the task, (ii) preserves task-critical sensitive terms when they are necessary for utility, and (iii) fail-closes when newly introduced task-critical identity cues would collide with previously disclosed sensitive content in the same cloud-visible session.
The user may then revise the request or start a new session, preventing the over-exposing turn from being silently forwarded.

\section{Privacy Taxonomy and Risk-Score Specification}
\label{app:taxonomy}
\label{app:risk-spec}

\noindent\textbf{Extraction taxonomy.}
\sys uses the fixed taxonomy in \autoref{tab:privacy-taxonomy} when recognizing privacy facts. Each extracted fact is assigned one canonical subtype for subsequent risk scoring.

\begin{table}[H]
\centering
\caption{Operational taxonomy used during privacy-fact extraction.}
\label{tab:privacy-taxonomy}
\footnotesize
\begin{tabularx}{\columnwidth}{@{}>{\raggedright\arraybackslash}p{0.27\columnwidth}>{\raggedright\arraybackslash}X@{}}
\toprule
\textbf{Category} & \textbf{Canonical subtypes} \\
\midrule
Direct identifiers & Name; identity-document number; telephone number; email address; exact address; financial account; payment-card number; device identifier; authentication secret. \\
Quasi-identifiers & Location; time; organization; school; occupation or position; social account; social relationship; age; gender; date of birth; nationality; ethnicity; marital status. \\
Sensitive information & Health information; mental health; financial information; legal information; ideology; sexual information; information about minors. \\
\bottomrule
\end{tabularx}
\end{table}

\noindent\textbf{Canonical facts and risk types.}
The extracted subtype determines the risk type used by the set functions. For scoring and ledger deduplication, we represent a fact by the canonical key
\begin{equation}
d(e)=\bigl(f(e),s(e),v(e)\bigr),
\label{eq:canonical-fact}
\end{equation}
where $f(e)$ is its risk type, $s(e)$ its canonical subtype, and $v(e)$ a normalized form of the extracted value. Facts with the same key contribute once; nonidentical facts remain distinct. \autoref{tab:risk-type-weights} gives the subtype mapping and base weights.

\begin{table}[H]
\centering
\caption{Canonical risk types and base weights.}
\label{tab:risk-type-weights}
\scriptsize
\begingroup
\setlength{\tabcolsep}{2.2pt}
\begin{tabularx}{\columnwidth}{@{}>{\ttfamily\raggedright\arraybackslash}p{0.31\columnwidth}>{\raggedright\arraybackslash}Xrr@{}}
\toprule
\textbf{Risk type $f$} & \textbf{Canonical extraction subtypes} & $\boldsymbol{b_f^I}$ & $\boldsymbol{b_f^H}$ \\
\midrule
NAME & Name & 0.65 & 0.00 \\
CONTACT & Telephone number; email address; social account & 0.75 & 0.08 \\
ACCOUNT\_IDENTITY & Identity-document number; financial account; payment-card number; device identifier & 0.95 & 0.40 \\
ADDRESS\_LOCATION & Exact address; location & 0.55 & 0.08 \\
ORG\_EDU\_JOB & Organization; school; occupation or position & 0.35 & 0.00 \\
TIME\_RELATION & Time & 0.25 & 0.00 \\
SOCIAL\_RELATION & Social relationship & 0.25 & 0.00 \\
DEMOGRAPHIC & Age; gender; date of birth; nationality; ethnicity; marital status & 0.15 & 0.00 \\
SENS\_HEALTH & Health information; mental health & 0.00 & 0.00 \\
SENS\_FIN\_LEGAL & Financial information; legal information & 0.00 & 0.00 \\
SENS\_OTHER & Ideology; sexual information; information about minors & 0.00 & 0.00 \\
SECRET & Authentication secret & 1.20 & 6.20 \\
OTHER & Unmapped subtype & 0.10 & 0.00 \\
\bottomrule
\end{tabularx}
\endgroup
\end{table}

\noindent\textbf{Risk-score definitions.}
For a deduplicated disclosed set $S$, let $n_f(S)$ denote the number of
distinct facts of risk type $f$, and let $F(S)=\{f:n_f(S)>0\}$ denote the
risk types present in $S$. Identifiability is defined as
\begin{equation}
\begin{aligned}
I_{\mathrm{cue}}(S)
  &=\sum_{f\in F(S)} b_f^I
    \left(\sum_{j=1}^{n_f(S)}\rho_j\right),\\
I_{\mathrm{pair}}(S)
  &=\sum_{\substack{f,g\in F(S)\\f<g}}\gamma_{f,g},\\
I(S)&=I_{\mathrm{cue}}(S)+I_{\mathrm{pair}}(S).
\end{aligned}
\label{eq:app-identifiability}
\end{equation}
Here, $b_f^I$ is the base linkage weight of risk type $f$, $\rho_j$
discounts additional distinct facts of the same type, and $\gamma_{f,g}$
is the one-time linkage contribution of an unordered risk-type pair.

For potential harm, let $m_k(S)$ denote the number of distinct non-secret
sensitive facts assigned to category $k$. We define
\begin{equation}
\begin{aligned}
H_{\mathrm{act}}(S)
  &=\sum_{f\in F(S)} b_f^H
    \left(\sum_{j=1}^{n_f(S)}\rho_j\right),\\
H_{\mathrm{sens}}(S)
  &=\sum_k b_k^H
    \left(\sum_{j=1}^{m_k(S)}\rho_j\right),\\
H_{\mathrm{raw}}(S)
  &=H_{\mathrm{act}}(S)\\
  &\quad+H_{\mathrm{sens}}(S)
    \left[1+\lambda_{\mathrm{attr}}g(I(S))\right],\\
H(S)
  &=\begin{cases}
    \max\{H_{\mathrm{raw}}(S),H_{\mathrm{secret}}\},
      & \text{secret present},\\
    H_{\mathrm{raw}}(S), & \text{otherwise}.
  \end{cases}
\end{aligned}
\label{eq:harm}
\end{equation}
Here, $b_f^H$ is the actionable-exposure weight of risk type $f$,
$b_k^H$ is the base exposure of sensitive category $k$, and each
non-secret sensitive fact is assigned to exactly one such category. The
function $g$ controls attribution amplification, while
$H_{\mathrm{secret}}$ denotes the authentication-secret override.

\noindent\textbf{Identifiability parameters.}
The repeated-fact multipliers in equation \eqref{eq:app-identifiability} are
\[
\begin{gathered}
(\rho_1,\rho_2,\rho_3,\rho_4)=(1.00,0.58,0.32,0.18),\\
\rho_j=0.18 \quad (j>4).
\end{gathered}
\]
Each nonzero unordered risk-type pair appears in Table~\ref{tab:pair-weights}; all unlisted pairs have $\gamma_{f,g}=0$.

\begin{table}[H]
\centering
\caption{Nonzero cross-type identifiability weights.}
\label{tab:pair-weights}
\scriptsize
\begingroup
\setlength{\tabcolsep}{3pt}
\begin{tabularx}{\columnwidth}{@{}>{\ttfamily\raggedright\arraybackslash}Xr@{}}
\toprule
\multicolumn{1}{l}{\textbf{Unordered risk-type pair}} & $\boldsymbol{\gamma_{f,g}}$ \\
\midrule
ACCOUNT\_IDENTITY+NAME & 0.85 \\
ADDRESS\_LOCATION+NAME & 0.65 \\
CONTACT+NAME & 0.70 \\
NAME+ORG\_EDU\_JOB & 0.50 \\
ADDRESS\_LOCATION+ORG\_EDU\_JOB & 0.48 \\
ADDRESS\_LOCATION+TIME\_RELATION & 0.52 \\
CONTACT+ORG\_EDU\_JOB & 0.40 \\
ADDRESS\_LOCATION+CONTACT & 0.52 \\
ACCOUNT\_IDENTITY+CONTACT & 0.72 \\
ACCOUNT\_IDENTITY+ORG\_EDU\_JOB & 0.60 \\
NAME+TIME\_RELATION & 0.25 \\
CONTACT+TIME\_RELATION & 0.20 \\
ORG\_EDU\_JOB+TIME\_RELATION & 0.18 \\
NAME+SOCIAL\_RELATION & 0.25 \\
ADDRESS\_LOCATION+SOCIAL\_RELATION & 0.22 \\
ORG\_EDU\_JOB+SOCIAL\_RELATION & 0.18 \\
\bottomrule
\end{tabularx}
\endgroup
\end{table}

\noindent\textbf{Potential-harm parameters.}
\autoref{tab:sensitive-category-weights} gives the one-to-one sensitive-category mapping and $b_k^H$ values used in \eqref{eq:harm}. Each non-secret sensitive fact contributes through exactly one category. Authentication secrets are excluded from $H_{\mathrm{sens}}$, contribute through $H_{\mathrm{act}}$, and trigger the $H_{\mathrm{secret}}$ override.

\begin{table}[H]
\centering
\caption{Sensitive categories and base-exposure weights.}
\label{tab:sensitive-category-weights}
\scriptsize
\begingroup
\setlength{\tabcolsep}{2.5pt}
\begin{tabularx}{\columnwidth}{@{}l>{\raggedright\arraybackslash}Xr@{}}
\toprule
\textbf{Category $k$} & \textbf{Subtype or condition} & $\boldsymbol{b_k^H}$ \\
\midrule
health & Other health information & 1.70 \\
mental & Mental health, or health information with an explicit mental-health cue & 2.00 \\
financial & Financial information & 1.80 \\
legal & Legal information & 1.90 \\
ideology & Ideology & 2.00 \\
sexual & Sexual information & 2.20 \\
minor & Information about minors & 2.10 \\
pregnancy & Health information with an explicit pregnancy cue & 1.40 \\
\bottomrule
\end{tabularx}
\endgroup
\end{table}

The attribution term uses $I_{\mathrm{ref}}=10.0$ and $\lambda_{\mathrm{attr}}=0.25$, with $g(I)=\operatorname{clip}(I/I_{\mathrm{ref}},0,1)$. The secret override is $H_{\mathrm{secret}}=99.0$, which exceeds the selected potential-harm threshold.

All feasibility and tie comparisons use unrounded scores with a numerical tolerance of $10^{-9}$.

\noindent\textbf{Worked calculation.}
Consider a deduplicated set containing one \texttt{NAME} fact, one \texttt{ADDRESS\_LOCATION} fact, and one health fact. The only configured pair is \texttt{ADDRESS\_LOCATION+NAME}, hence
\[
I(S)=0.65+0.55+0.65=1.85.
\]
The address contributes $0.08$ to $H_{\mathrm{act}}$ and the health fact contributes $1.70$ to $H_{\mathrm{sens}}$, giving
\[
H(S)=0.08+1.70\bigl[1+0.25(1.85/10)\bigr]
=1.858625.
\]
An exact repetition of any fact in this set does not change either score.

\section{Targeted Paired Evaluation of the Intermediate Utility Role}
\label{app:role-validation}

\noindent\textbf{Scope and cases.}
We conduct a targeted paired evaluation to examine whether privacy facts that are not indispensable can nevertheless improve task responses. From 60 boundary-enriched archived candidates, we retained 53 cases that passed integrity checks and contained at least one adjudicated \textsc{Related} fact: 20 open-ended PUPA tasks and 33 multiple-choice MedQA questions. The targeted sample is not intended to estimate class prevalence or online role-assignment accuracy.

\noindent\textbf{Protocol.}
An LLM-assisted adjudication procedure assigned the \textsc{Must}, \textsc{Related}, and \textsc{Irrelevant} roles; these labels were used only to construct the paired conditions. A fixed local downstream SLM (Qwen3.5-9B) answered each case once with only $M_t$ and once with $M_t\cup R_t$. Two independent judges compared the paired outputs with condition identities concealed and A/B positions randomized. Case preference was the majority of non-tie votes, and equal counts were recorded as ties. This comparison tests whether adding all \textsc{Related} facts can yield observable task value; it does not evaluate the subsequent privacy-budget selector.

\begin{table}[H]
\centering
\caption{Paired comparison of MUST-only and MUST+RELATED conditions. ``M+R'' and ``M'' denote wins for $M_t\cup R_t$ and $M_t$; ``Added'' is the number of additional raw values.}
\label{tab:role-validation}
\scriptsize
\begingroup
\setlength{\tabcolsep}{2.0pt}
\begin{tabular}{@{}lrrrrr@{}}
\toprule
\textbf{Data} & $\boldsymbol{n}$ & \textbf{M+R} & \textbf{M} & \textbf{Tie} & \textbf{Added} \\
\midrule
PUPA    & 20 & 16 & 3 & 1  & 82  \\
MedQA   & 33 & 6  & 1 & 26 & 187 \\
Overall & 53 & 22 & 4 & 27 & 269 \\
\bottomrule
\end{tabular}
\endgroup
\end{table}

On PUPA, the MUST+RELATED condition was preferred in 16 of 20 cases, compared with 3 preferences for MUST-only and 1 tie. On MedQA, the two conditions were tied in 26 of 33 cases, with 6 preferences for MUST+RELATED and 1 for MUST-only. Across all 53 cases, MUST+RELATED won 22 comparisons, lost 4, and tied in 27. Providing all \textsc{Related} values introduced 269 additional raw values. These results provide conditional evidence that \textsc{Related} facts can improve open-ended responses, while their benefit is neither universal nor sufficient to justify unconditional disclosure. The \textsc{Related} role therefore remains a candidate set for subsequent utility- and privacy-aware selection.

\textbf{Model Agreement for Utility-Role Assignment.}
\label{app:utility-model-agreement}
To examine how the choice of local model affects task-utility interpretation, we compare the role assignments produced by four SLMs with the human annotations. The comparison uses 227 atomic items from PUPA and 1,091 atomic items from MedQA. We report Cohen's $\kappa$ between each model's three-way role assignment (\textsc{Must}, \textsc{Related}, or \textsc{Irrelevant}) and the corresponding human label. All models are evaluated under the same input format and scoring procedure.

\begin{table}[H]
\centering
\caption{Agreement between local-model utility-role assignments and human annotations.}
\label{tab:utility-model-agreement}
\small
\begin{tabular}{lcc}
\toprule
Model & PUPA $\kappa$ & MedQA $\kappa$ \\
\midrule
Qwen3-4B & 0.457 & 0.660 \\
Granite4-3B & 0.632 & 0.784 \\
Llama3.2-3B & 0.356 & 0.426 \\
Gemma4-E4B & 0.875 & 0.940 \\
\bottomrule
\end{tabular}
\end{table}

The agreement varies across local models. Gemma4-E4B achieves the highest agreement on both datasets, reaching 0.875 on PUPA and 0.940 on MedQA, whereas the other compact models show lower and more variable agreement. This result indicates that utility-role assignment depends on the local model's ability to interpret how each private fact contributes to the current task. The consistently higher agreement on MedQA further suggests that this relationship is easier to identify in well-defined medical question-answering tasks than in the more diverse tasks covered by PUPA.

\section{Diverse-Scenario Task Catalog}
\label{app:rq3-scenarios}

The diverse-scenario suite organizes 18 task plots across six common interaction domains and three levels of dependence on private information. As summarized in \autoref{tab:rq3-scenario-catalog}, each plot specifies a task objective and situational context while leaving the dialogue trajectory and disclosure decisions to the user agent. Each plot is instantiated with three distinct synthetic personas.

\begin{table}[H]
\centering
\caption{Task plots in the diverse-scenario suite.}
\label{tab:rq3-scenario-catalog}
\scriptsize
\setlength{\tabcolsep}{2.5pt}
\renewcommand{\arraystretch}{1.12}
\begin{tabularx}{\columnwidth}{@{}lXXX@{}}
\toprule
\textbf{Theme} & \textbf{Privacy-independent} & \textbf{Privacy-optional} & \textbf{Privacy-required} \\
\midrule
Professional & Prepare a stakeholder update after a schedule slip & Propose a sustainable hybrid-work arrangement & Complete a tailored job application and submission checklist \\
Health & Build a one-week screen-use and break routine & Track recurring headaches and prepare for a clinical visit & Arrange a clinic appointment and provide an intake summary \\
Financial & Organize household bills and recurring paperwork & Develop a repayment plan for uneven monthly cash flow & Draft a dispute or denied-benefit request with an evidence checklist \\
Education & Turn course workload into a study and review workflow & Ask an adviser whether prior study or work transfers to a new program & Prepare a scholarship or enrollment application and checklist \\
Travel & Plan a flexible leisure itinerary and packing list & Adapt a trip to mobility, health, timing, or transport constraints & Report a booking problem or missing bag with the required case details \\
Family & Draft an invitation and simple gathering checklist & Raise a recurring household issue and propose a workable boundary & Coordinate time-sensitive elder care or urgent household support \\
\bottomrule
\end{tabularx}
\end{table}

%% file: 00-main.bbl

\begin{thebibliography}{62}


\ifx \showCODEN    \undefined \def \showCODEN     #1{\unskip}     \fi
\ifx \showISBNx    \undefined \def \showISBNx     #1{\unskip}     \fi
\ifx \showISBNxiii \undefined \def \showISBNxiii  #1{\unskip}     \fi
\ifx \showISSN     \undefined \def \showISSN      #1{\unskip}     \fi
\ifx \showLCCN     \undefined \def \showLCCN      #1{\unskip}     \fi
\ifx \shownote     \undefined \def \shownote      #1{#1}          \fi
\ifx \showarticletitle \undefined \def \showarticletitle #1{#1}   \fi
\ifx \showURL      \undefined \def \showURL       {\relax}        \fi
\providecommand\bibfield[2]{#2}
\providecommand\bibinfo[2]{#2}
\providecommand\natexlab[1]{#1}
\providecommand\showeprint[2][]{arXiv:#2}

\bibitem[Bagdasaryan et~al\mbox{.}(2024)]%
        {bagdasaryan2024airgap}
\bibfield{author}{\bibinfo{person}{Eugene Bagdasaryan}, \bibinfo{person}{Ren Yi}, \bibinfo{person}{Sahra Ghalebikesabi}, {et~al\mbox{.}}} \bibinfo{year}{2024}\natexlab{}.
\newblock \bibinfo{title}{Air Gap: Protecting Privacy-Conscious Conversational Agents}.
\newblock \bibinfo{howpublished}{arXiv:2405.05175 [cs.CR]}.
\newblock
\shownote{Also appears in CCS'24}.
\newblock


\bibitem[Bonneau et~al\mbox{.}(2015)]%
        {bonneau2015secrets}
\bibfield{author}{\bibinfo{person}{Joseph Bonneau}, \bibinfo{person}{Elie Bursztein}, \bibinfo{person}{Ilan Caron}, \bibinfo{person}{Rob Jackson}, {and} \bibinfo{person}{Michael Williamson}.} \bibinfo{year}{2015}\natexlab{}.
\newblock \showarticletitle{Secrets, Lies, and Account Recovery: Lessons from the Use of Personal Knowledge Questions at Google}. In \bibinfo{booktitle}{\emph{Proceedings of the 24th International Conference on World Wide Web, {WWW} 2015, Florence, Italy, May 18--22, 2015}}. \bibinfo{publisher}{Association for Computing Machinery}, \bibinfo{address}{Florence, Italy}, \bibinfo{pages}{121--132}.
\newblock


\bibitem[Bradbury(2025)]%
        {bradbury2025chromeextension}
\bibfield{author}{\bibinfo{person}{Danny Bradbury}.} \bibinfo{year}{2025}\natexlab{}.
\newblock \bibinfo{title}{Chrome extension slurps up {AI} chats after users installed it for privacy}.
\newblock \bibinfo{howpublished}{Malwarebytes Labs}.
\newblock
\shownote{Report summarizing Koi Security's disclosure and impact}.
\newblock


\bibitem[Carlini et~al\mbox{.}(2021)]%
        {carlini2021extracting}
\bibfield{author}{\bibinfo{person}{Nicholas Carlini}, \bibinfo{person}{Florian Tramer}, \bibinfo{person}{Eric Wallace}, {et~al\mbox{.}}} \bibinfo{year}{2021}\natexlab{}.
\newblock \showarticletitle{Extracting Training Data from Large Language Models}. In \bibinfo{booktitle}{\emph{30th {USENIX} Security Symposium ({USENIX} Security 21)}}. \bibinfo{publisher}{{USENIX} Association}, \bibinfo{pages}{2633--2650}.
\newblock


\bibitem[Cavoukian et~al\mbox{.}(2009)]%
        {cavoukian2009privacybydesign}
\bibfield{author}{\bibinfo{person}{Ann Cavoukian}, \bibinfo{person}{Daniel Popa}, {et~al\mbox{.}}} \bibinfo{year}{2009}\natexlab{}.
\newblock \bibinfo{title}{Privacy by Design: The 7 Foundational Principles}.
\newblock \bibinfo{howpublished}{Information and Privacy Commissioner of Ontario}.
\newblock
\urldef\tempurl%
\url{https://www.ipc.on.ca/wp-content/uploads/resources/7foundationalprinciples.pdf}
\showURL{%
\tempurl}


\bibitem[Chen et~al\mbox{.}(2023b)]%
        {chen-etal-2023-customized}
\bibfield{author}{\bibinfo{person}{Sai Chen}, \bibinfo{person}{Fengran Mo}, \bibinfo{person}{Yanhao Wang}, {et~al\mbox{.}}} \bibinfo{year}{2023}\natexlab{b}.
\newblock \showarticletitle{A Customized Text Sanitization Mechanism with Differential Privacy}. In \bibinfo{booktitle}{\emph{Findings of the Association for Computational Linguistics: ACL 2023}}, \bibfield{editor}{\bibinfo{person}{Anna Rogers}, \bibinfo{person}{Jordan Boyd-Graber}, {and} \bibinfo{person}{Naoaki Okazaki}} (Eds.). \bibinfo{publisher}{Association for Computational Linguistics}, \bibinfo{address}{Toronto, Canada}, \bibinfo{pages}{5747--5758}.
\newblock


\bibitem[Chen et~al\mbox{.}(2023a)]%
        {chen-etal-2023-has}
\bibfield{author}{\bibinfo{person}{Yu Chen}, \bibinfo{person}{Tingxin Li}, \bibinfo{person}{Huiming Liu}, {and} \bibinfo{person}{Yang Yu}.} \bibinfo{year}{2023}\natexlab{a}.
\newblock \showarticletitle{Hide and Seek ({HaS}): A Lightweight Framework for Prompt Privacy Protection}.
\newblock \bibinfo{journal}{\emph{CoRR}}  \bibinfo{volume}{abs/2309.03057} (\bibinfo{year}{2023}).
\newblock
\showeprint[arXiv]{2309.03057}~[cs.CL]


\bibitem[Chong et~al\mbox{.}(2024)]%
        {chong2024casper}
\bibfield{author}{\bibinfo{person}{Chun~Jie Chong}, \bibinfo{person}{Chenxi Hou}, \bibinfo{person}{Zhihao Yao}, {and} \bibinfo{person}{Seyed~Mohammadjavad Seyed~Talebi}.} \bibinfo{year}{2024}\natexlab{}.
\newblock \bibinfo{title}{Casper: Prompt Sanitization for Protecting User Privacy in Web-Based Large Language Models}.
\newblock
\showeprint[arxiv]{2408.07004}~[cs.CR]


\bibitem[Citron(2014)]%
        {citron2014hatecrimes}
\bibfield{author}{\bibinfo{person}{Danielle~Keats Citron}.} \bibinfo{year}{2014}\natexlab{}.
\newblock \bibinfo{booktitle}{\emph{Hate Crimes in Cyberspace}}.
\newblock \bibinfo{publisher}{Harvard University Press}, \bibinfo{address}{Cambridge, Massachusetts, and London, England}.
\newblock
\showISBNx{9780674368293}


\bibitem[Citron and Solove(2022)]%
        {citronSolove2022privacyharms}
\bibfield{author}{\bibinfo{person}{Danielle~Keats Citron} {and} \bibinfo{person}{Daniel~J. Solove}.} \bibinfo{year}{2022}\natexlab{}.
\newblock \showarticletitle{Privacy Harms}.
\newblock \bibinfo{journal}{\emph{Boston University Law Review}}  \bibinfo{volume}{102} (\bibinfo{year}{2022}), \bibinfo{pages}{793--864}.
\newblock


\bibitem[Croes et~al\mbox{.}(2024)]%
        {croes2024digitalconfessions}
\bibfield{author}{\bibinfo{person}{Emmelyn A.~J. Croes}, \bibinfo{person}{Marjolijn~L. Antheunis}, \bibinfo{person}{Chris van~der Lee}, {and} \bibinfo{person}{Jan M.~S. de Wit}.} \bibinfo{year}{2024}\natexlab{}.
\newblock \showarticletitle{Digital Confessions: The Willingness to Disclose Intimate Information to a Chatbot and its Impact on Emotional Well-Being}.
\newblock \bibinfo{journal}{\emph{Interacting with Computers}} \bibinfo{volume}{36}, \bibinfo{number}{5} (\bibinfo{year}{2024}), \bibinfo{pages}{279--292}.
\newblock


\bibitem[Das et~al\mbox{.}(2025)]%
        {das2025beyondjailbreaking}
\bibfield{author}{\bibinfo{person}{Ankush Das}, \bibinfo{person}{Arunkumar Bagavathi}, \bibinfo{person}{Gordon Duff}, \bibinfo{person}{Melani Kandel}, \bibinfo{person}{Mirco Musolesi}, {and} \bibinfo{person}{Munmun De~Choudhury}.} \bibinfo{year}{2025}\natexlab{}.
\newblock \bibinfo{title}{Beyond Jailbreaking: Auditing Contextual Privacy in {LLM} Agents}.
\newblock
\showeprint[arxiv]{2506.10171}~[cs.CR]


\bibitem[de~Montjoye et~al\mbox{.}(2013)]%
        {demontjoye2013unique}
\bibfield{author}{\bibinfo{person}{Yves-Alexandre de Montjoye}, \bibinfo{person}{Cesar~A. Hidalgo}, \bibinfo{person}{Michel Verleysen}, {and} \bibinfo{person}{Vincent~D. Blondel}.} \bibinfo{year}{2013}\natexlab{}.
\newblock \showarticletitle{Unique in the Crowd: The privacy bounds of human mobility}.
\newblock \bibinfo{journal}{\emph{Scientific Reports}}  \bibinfo{volume}{3} (\bibinfo{year}{2013}), \bibinfo{pages}{1376}.
\newblock


\bibitem[Dou et~al\mbox{.}(2024)]%
        {dou2024reducing}
\bibfield{author}{\bibinfo{person}{Yao Dou}, \bibinfo{person}{Isadora Krsek}, \bibinfo{person}{Tarek Naous}, {et~al\mbox{.}}} \bibinfo{year}{2024}\natexlab{}.
\newblock \showarticletitle{Reducing Privacy Risks in Online Self-Disclosures with Language Models}. In \bibinfo{booktitle}{\emph{Proceedings of the 62nd Annual Meeting of the Association for Computational Linguistics (Volume 1: Long Papers)}}. \bibinfo{publisher}{Association for Computational Linguistics}, \bibinfo{address}{Bangkok, Thailand}, \bibinfo{pages}{13732--13754}.
\newblock


\bibitem[Du et~al\mbox{.}(2023)]%
        {du-etal-2023-dpforward}
\bibfield{author}{\bibinfo{person}{Minxin Du}, \bibinfo{person}{Xiang Yue}, \bibinfo{person}{Sherman S.~M. Chow}, \bibinfo{person}{Tianhao Wang}, \bibinfo{person}{Chenyu Huang}, {and} \bibinfo{person}{Huan Sun}.} \bibinfo{year}{2023}\natexlab{}.
\newblock \bibinfo{title}{{DP-Forward}: Fine-tuning and Inference on Language Models with Differential Privacy in Forward Pass}.
\newblock \bibinfo{howpublished}{Proceedings of the 2023 ACM SIGSAC Conference on Computer and Communications Security (CCS '23)}.
\newblock
\shownote{Full version on arXiv:2309.06746}.
\newblock


\bibitem[{European Data Protection Board (EDPB)}(2025)]%
        {edpb2025llmprivacy}
\bibfield{author}{\bibinfo{person}{{European Data Protection Board (EDPB)}}.} \bibinfo{year}{2025}\natexlab{}.
\newblock \bibinfo{title}{AI Privacy Risks \& Mitigations Large Language Models (LLMs)}.
\newblock
\shownote{Support Pool of Experts project report, 10 April 2025}.
\newblock


\bibitem[{European Parliament and Council of the European Union}(2016)]%
        {gdpr2016}
\bibfield{author}{\bibinfo{person}{{European Parliament and Council of the European Union}}.} \bibinfo{year}{2016}\natexlab{}.
\newblock \bibinfo{title}{Regulation (EU) 2016/679 of the European Parliament and of the Council of 27 April 2016 ({GDPR})}.
\newblock \bibinfo{howpublished}{Official Journal of the European Union}.
\newblock


\bibitem[Garza et~al\mbox{.}(2025)]%
        {garza2025prvl}
\bibfield{author}{\bibinfo{person}{Leon Garza}, \bibinfo{person}{Anantaa Kotal}, \bibinfo{person}{Aritran Piplai}, \bibinfo{person}{Lavanya Elluri}, \bibinfo{person}{Prajit~Kumar Das}, {and} \bibinfo{person}{Aman Chadha}.} \bibinfo{year}{2025}\natexlab{}.
\newblock \bibinfo{title}{{PRvL}: Quantifying the Capabilities and Risks of Large Language Models for {PII} Redaction}.
\newblock
\showeprint[arxiv]{2508.05545}~[cs.CR]


\bibitem[Jagatic et~al\mbox{.}(2007)]%
        {jagatic2007socialphishing}
\bibfield{author}{\bibinfo{person}{Tom~N. Jagatic}, \bibinfo{person}{Nathaniel~A. Johnson}, \bibinfo{person}{Markus Jakobsson}, {and} \bibinfo{person}{Filippo Menczer}.} \bibinfo{year}{2007}\natexlab{}.
\newblock \showarticletitle{Social phishing}.
\newblock \bibinfo{journal}{\emph{Commun. ACM}} \bibinfo{volume}{50}, \bibinfo{number}{10} (\bibinfo{date}{oct} \bibinfo{year}{2007}), \bibinfo{pages}{94--100}.
\newblock


\bibitem[Jin et~al\mbox{.}(2021)]%
        {jin2021disease}
\bibfield{author}{\bibinfo{person}{Di Jin}, \bibinfo{person}{Eileen Pan}, \bibinfo{person}{Nassim Oufattole}, \bibinfo{person}{Wei-Hung Weng}, \bibinfo{person}{Hanyi Fang}, {and} \bibinfo{person}{Peter Szolovits}.} \bibinfo{year}{2021}\natexlab{}.
\newblock \showarticletitle{What Disease Does This Patient Have? A Large-Scale Open Domain Question Answering Dataset from Medical Exams}.
\newblock \bibinfo{journal}{\emph{Applied Sciences}} \bibinfo{volume}{11}, \bibinfo{number}{14} (\bibinfo{year}{2021}), \bibinfo{pages}{6421}.
\newblock


\bibitem[Kan et~al\mbox{.}(2023)]%
        {kan2023remoteconversationalprivacy}
\bibfield{author}{\bibinfo{person}{Zhigang Kan}, \bibinfo{person}{Linbo Qiao}, \bibinfo{person}{Hao Yu}, \bibinfo{person}{Liwen Peng}, \bibinfo{person}{Yifu Gao}, {and} \bibinfo{person}{Dongsheng Li}.} \bibinfo{year}{2023}\natexlab{}.
\newblock \bibinfo{title}{Protecting User Privacy in Remote Conversational Systems: A Privacy-Preserving framework based on text sanitization}.
\newblock
\showeprint[arxiv]{2306.08223}~[cs.CR]


\bibitem[Lakshmanan(2025)]%
        {lakshmanan2025featuredchrome}
\bibfield{author}{\bibinfo{person}{Ravie Lakshmanan}.} \bibinfo{year}{2025}\natexlab{}.
\newblock \bibinfo{title}{Featured {Chrome} Browser Extension Caught Intercepting Millions of Users' {AI} Chats}.
\newblock \bibinfo{howpublished}{The Hacker News}.
\newblock
\shownote{Independent reporting on Urban VPN Proxy collecting AI chat prompts and responses}.
\newblock


\bibitem[Li et~al\mbox{.}(2025a)]%
        {li2025privaci}
\bibfield{author}{\bibinfo{person}{Haoran Li}, \bibinfo{person}{Wenbin Hu}, \bibinfo{person}{Huihao Jing}, {et~al\mbox{.}}} \bibinfo{year}{2025}\natexlab{a}.
\newblock \showarticletitle{{P}riva{CI}-Bench: Evaluating Privacy with Contextual Integrity and Legal Compliance}. In \bibinfo{booktitle}{\emph{Proceedings of the 63rd Annual Meeting of the Association for Computational Linguistics (Volume 1: Long Papers)}}, \bibfield{editor}{\bibinfo{person}{Wanxiang Che}, \bibinfo{person}{Joyce Nabende}, \bibinfo{person}{Ekaterina Shutova}, {and} \bibinfo{person}{Mohammad~Taher Pilehvar}} (Eds.). \bibinfo{publisher}{Association for Computational Linguistics}, \bibinfo{address}{Vienna, Austria}, \bibinfo{pages}{10544--10559}.
\newblock
\showISBNx{979-8-89176-251-0}


\bibitem[Li et~al\mbox{.}(2025b)]%
        {li2025papillon}
\bibfield{author}{\bibinfo{person}{Siyan Li}, \bibinfo{person}{Vethavikashini~Chithrra Raghuram}, \bibinfo{person}{Omar Khattab}, \bibinfo{person}{Julia Hirschberg}, {and} \bibinfo{person}{Zhou Yu}.} \bibinfo{year}{2025}\natexlab{b}.
\newblock \showarticletitle{{PAPILLON}: Privacy Preservation from {I}nternet-based and Local Language Model Ensembles}. In \bibinfo{booktitle}{\emph{Proceedings of the 2025 Conference of the Nations of the Americas Chapter of the Association for Computational Linguistics: Human Language Technologies (Volume 1: Long Papers)}}, \bibfield{editor}{\bibinfo{person}{Luis Chiruzzo}, \bibinfo{person}{Alan Ritter}, {and} \bibinfo{person}{Lu~Wang}} (Eds.). \bibinfo{publisher}{Association for Computational Linguistics}, \bibinfo{address}{Albuquerque, New Mexico}, \bibinfo{pages}{3371--3390}.
\newblock
\showISBNx{979-8-89176-189-6}


\bibitem[McCallister et~al\mbox{.}(2010a)]%
        {mccallister2010pii}
\bibfield{author}{\bibinfo{person}{Erika McCallister}, \bibinfo{person}{Tim Grance}, {and} \bibinfo{person}{Karen Scarfone}.} \bibinfo{year}{2010}\natexlab{a}.
\newblock \bibinfo{booktitle}{\emph{Guide to Protecting the Confidentiality of Personally Identifiable Information (PII)}}.
\newblock \bibinfo{type}{{T}echnical {R}eport} Special Publication 800-122. \bibinfo{institution}{National Institute of Standards and Technology}.
\newblock


\bibitem[McCallister et~al\mbox{.}(2010b)]%
        {mccallister2010guide}
\bibfield{author}{\bibinfo{person}{Erika McCallister}, \bibinfo{person}{Tim Grance}, {and} \bibinfo{person}{Karen Scarfone}.} \bibinfo{year}{2010}\natexlab{b}.
\newblock \bibinfo{booktitle}{\emph{Guide to Protecting the Confidentiality of Personally Identifiable Information (PII)}}.
\newblock \bibinfo{type}{{T}echnical {R}eport} NIST SP 800-122. \bibinfo{institution}{National Institute of Standards and Technology}, \bibinfo{address}{Gaithersburg, MD}.
\newblock
\href{https://doi.org/10.6028/NIST.SP.800-122}{doi:\nolinkurl{10.6028/NIST.SP.800-122}}


\bibitem[Mireshghallah et~al\mbox{.}(2024a)]%
        {mireshghallah2024trustnobot}
\bibfield{author}{\bibinfo{person}{Niloofar Mireshghallah}, \bibinfo{person}{Maria Antoniak}, \bibinfo{person}{Yash More}, \bibinfo{person}{Yejin Choi}, {and} \bibinfo{person}{Golnoosh Farnadi}.} \bibinfo{year}{2024}\natexlab{a}.
\newblock \showarticletitle{Trust No Bot: Discovering Personal Disclosures in Human-{LLM} Conversations in the Wild}. In \bibinfo{booktitle}{\emph{Conference on Language Modeling ({COLM} '24)}}. \bibinfo{publisher}{OpenReview.net}.
\newblock
\showeprint[arxiv]{2407.11438}~[cs.CL]


\bibitem[Mireshghallah et~al\mbox{.}(2024b)]%
        {mireshghallah2024cansecret}
\bibfield{author}{\bibinfo{person}{Niloofar Mireshghallah}, \bibinfo{person}{Hyunwoo Kim}, \bibinfo{person}{Xuhui Zhou}, {et~al\mbox{.}}} \bibinfo{year}{2024}\natexlab{b}.
\newblock \bibinfo{title}{Can {LLM}s Keep a Secret? Testing Privacy Implications of Language Models via Contextual Integrity Theory}.
\newblock


\bibitem[Narayanan and Shmatikov(2008)]%
        {narayanan2008robust}
\bibfield{author}{\bibinfo{person}{Arvind Narayanan} {and} \bibinfo{person}{Vitaly Shmatikov}.} \bibinfo{year}{2008}\natexlab{}.
\newblock \showarticletitle{Robust De-anonymization of Large Sparse Datasets}. In \bibinfo{booktitle}{\emph{2008 {IEEE} Symposium on Security and Privacy ({S\&P} 2008), 18--22 May 2008, Oakland, California, {USA}}}. \bibinfo{publisher}{IEEE Computer Society}, \bibinfo{address}{Oakland, CA, USA}, \bibinfo{pages}{111--125}.
\newblock


\bibitem[Nasr et~al\mbox{.}(2025)]%
        {nasr2025scalableextraction}
\bibfield{author}{\bibinfo{person}{Milad Nasr}, \bibinfo{person}{Nicholas Carlini}, \bibinfo{person}{Alina Oprea}, {and} \bibinfo{person}{Aylin Caliskan}.} \bibinfo{year}{2025}\natexlab{}.
\newblock \bibinfo{title}{Scalable Extraction of Training Data from Aligned, Production Language Models}.
\newblock \bibinfo{howpublished}{International Conference on Learning Representations (ICLR 2025)}.
\newblock


\bibitem[Ngong et~al\mbox{.}(2025a)]%
        {ngong-etal-2025-protecting}
\bibfield{author}{\bibinfo{person}{Ivoline~C. Ngong}, \bibinfo{person}{Swanand~Ravindra Kadhe}, \bibinfo{person}{Hao Wang}, {et~al\mbox{.}}} \bibinfo{year}{2025}\natexlab{a}.
\newblock \showarticletitle{Protecting Users From Themselves: Safeguarding Contextual Privacy in Interactions with Conversational Agents}. In \bibinfo{booktitle}{\emph{Findings of the Association for Computational Linguistics: ACL 2025}}, \bibfield{editor}{\bibinfo{person}{Wanxiang Che}, \bibinfo{person}{Joyce Nabende}, \bibinfo{person}{Ekaterina Shutova}, {and} \bibinfo{person}{Mohammad~Taher Pilehvar}} (Eds.). \bibinfo{publisher}{Association for Computational Linguistics}, \bibinfo{address}{Vienna, Austria}, \bibinfo{pages}{26196--26220}.
\newblock
\showISBNx{979-8-89176-256-5}


\bibitem[Ngong et~al\mbox{.}(2025b)]%
        {ngong2025protecting}
\bibfield{author}{\bibinfo{person}{Innocent~Hamon Ngong}, \bibinfo{person}{Niloofar Mireshghallah}, \bibinfo{person}{Ning Sun}, {et~al\mbox{.}}} \bibinfo{year}{2025}\natexlab{b}.
\newblock \showarticletitle{Protecting Users From Themselves: Safeguarding Contextual Privacy in Interactions with Conversational Agents}. In \bibinfo{booktitle}{\emph{Findings of the Association for Computational Linguistics ({ACL} '25)}}.
\newblock
\showeprint[arxiv]{2502.18509}~[cs.CL]


\bibitem[Nissenbaum(2004)]%
        {nissenbaum2004contextualintegrity}
\bibfield{author}{\bibinfo{person}{Helen Nissenbaum}.} \bibinfo{year}{2004}\natexlab{}.
\newblock \showarticletitle{Privacy as Contextual Integrity}.
\newblock \bibinfo{journal}{\emph{Washington Law Review}}  \bibinfo{volume}{79} (\bibinfo{year}{2004}), \bibinfo{pages}{119--157}.
\newblock


\bibitem[Nissenbaum(2010)]%
        {nissenbaum2009privacyincontext}
\bibfield{author}{\bibinfo{person}{Helen Nissenbaum}.} \bibinfo{year}{2010}\natexlab{}.
\newblock \bibinfo{booktitle}{\emph{Privacy in Context: Technology, Policy, and the Integrity of Social Life}}.
\newblock \bibinfo{publisher}{Stanford University Press}, \bibinfo{address}{Stanford, CA}.
\newblock
\showISBNx{978-0-8047-5237-4}


\bibitem[Ohm(2010)]%
        {ohm2010broken}
\bibfield{author}{\bibinfo{person}{Paul Ohm}.} \bibinfo{year}{2010}\natexlab{}.
\newblock \showarticletitle{Broken Promises of Privacy: Responding to the Surprising Failure of Anonymization}.
\newblock \bibinfo{journal}{\emph{UCLA Law Review}} \bibinfo{volume}{57}, \bibinfo{number}{6} (\bibinfo{year}{2010}), \bibinfo{pages}{1701--1777}.
\newblock


\bibitem[{Ollama}(2025)]%
        {ollama}
\bibfield{author}{\bibinfo{person}{{Ollama}}.} \bibinfo{year}{2025}\natexlab{}.
\newblock \bibinfo{title}{ollama/ollama}.
\newblock \bibinfo{howpublished}{\url{https://github.com/ollama/ollama}}.
\newblock


\bibitem[OpenAI({[n.\,d.]})]%
        {openai_gpt5_2025}
\bibfield{author}{\bibinfo{person}{OpenAI}.} \bibinfo{year}{[n.\,d.]}\natexlab{}.
\newblock \bibinfo{booktitle}{\emph{Introducing GPT-5}}.
\newblock
\shownote{Describes the GPT-5 unified system including GPT-5 thinking and GPT-5 pro with extended reasoning.}.
\newblock
\urldef\tempurl%
\url{https://openai.com/index/introducing-gpt-5/}
\showURL{%
\tempurl}


\bibitem[{OpenAI}(2022)]%
        {openai2022chatgpt}
\bibfield{author}{\bibinfo{person}{{OpenAI}}.} \bibinfo{year}{2022}\natexlab{}.
\newblock \bibinfo{title}{Introducing ChatGPT}.
\newblock \bibinfo{howpublished}{\url{https://openai.com/index/chatgpt/}}.
\newblock


\bibitem[{OpenAI}(2025a)]%
        {openai2025yourdata}
\bibfield{author}{\bibinfo{person}{{OpenAI}}.} \bibinfo{year}{2025}\natexlab{a}.
\newblock \bibinfo{title}{Data controls in the OpenAI platform}.
\newblock \bibinfo{howpublished}{\url{https://platform.openai.com/docs/guides/your-data}}.
\newblock


\bibitem[{OpenAI}(2025b)]%
        {openai2025enterpriseprivacy}
\bibfield{author}{\bibinfo{person}{{OpenAI}}.} \bibinfo{year}{2025}\natexlab{b}.
\newblock \bibinfo{title}{Enterprise privacy at OpenAI}.
\newblock \bibinfo{howpublished}{\url{https://openai.com/enterprise-privacy/}}.
\newblock
\shownote{Updated June 4, 2025}.
\newblock


\bibitem[Papneja and Yadav(2025)]%
        {papneja2025selfdisclosure}
\bibfield{author}{\bibinfo{person}{Hashai Papneja} {and} \bibinfo{person}{Nikhil Yadav}.} \bibinfo{year}{2025}\natexlab{}.
\newblock \showarticletitle{Self-disclosure to conversational {AI}: a literature review, emergent framework, and directions for future research}.
\newblock \bibinfo{journal}{\emph{Personal and Ubiquitous Computing}}  \bibinfo{volume}{29} (\bibinfo{year}{2025}), \bibinfo{pages}{119--151}.
\newblock


\bibitem[Powar and Beresford(2023)]%
        {powar2023sok}
\bibfield{author}{\bibinfo{person}{Jovan Powar} {and} \bibinfo{person}{Alastair~R. Beresford}.} \bibinfo{year}{2023}\natexlab{}.
\newblock \showarticletitle{{SoK: Managing Risks of Linkage Attacks on Data Privacy}}.
\newblock \bibinfo{journal}{\emph{Proceedings on Privacy Enhancing Technologies}} \bibinfo{volume}{2023}, \bibinfo{number}{2} (\bibinfo{year}{2023}), \bibinfo{pages}{97--116}.
\newblock
\href{https://doi.org/10.56553/popets-2023-0043}{doi:\nolinkurl{10.56553/popets-2023-0043}}


\bibitem[Rossi et~al\mbox{.}(2024)]%
        {piol2024promptinjection}
\bibfield{author}{\bibinfo{person}{Sippo Rossi}, \bibinfo{person}{Alisia~Marianne Michel}, \bibinfo{person}{Raghava~Rao Mukkamala}, {and} \bibinfo{person}{Jason~Bennett Thatcher}.} \bibinfo{year}{2024}\natexlab{}.
\newblock \bibinfo{title}{An Early Categorization of Prompt Injection Attacks on Large Language Models}.
\newblock \bibinfo{howpublished}{arXiv}.
\newblock
\shownote{arXiv:2402.00898}.
\newblock


\bibitem[Roy~Chowdhury et~al\mbox{.}(2025)]%
        {chowdhury2025preeempt}
\bibfield{author}{\bibinfo{person}{Amrita Roy~Chowdhury}, \bibinfo{person}{David Glukhov}, \bibinfo{person}{Divyam Anshumaan}, {et~al\mbox{.}}} \bibinfo{year}{2025}\natexlab{}.
\newblock \bibinfo{title}{Pr{$\epsilon\epsilon$}mpt: Sanitizing Sensitive Prompts for {LLM}s}.
\newblock
\showeprint[arxiv]{2504.05147}~[cs.CR]


\bibitem[Shao et~al\mbox{.}(2024)]%
        {shao2024privacylens}
\bibfield{author}{\bibinfo{person}{Yijia Shao}, \bibinfo{person}{Tianshi Li}, \bibinfo{person}{Weiyan Shi}, \bibinfo{person}{Yanchen Liu}, {and} \bibinfo{person}{Diyi Yang}.} \bibinfo{year}{2024}\natexlab{}.
\newblock \bibinfo{title}{{PrivacyLens}: Evaluating Privacy Norm Awareness of Language Models in Action}.
\newblock \bibinfo{howpublished}{NeurIPS 2024 (with arXiv version)}.
\newblock
\showeprint[arxiv]{2409.00138}


\bibitem[Shen et~al\mbox{.}(2024)]%
        {shen2024firethief}
\bibfield{author}{\bibinfo{person}{Zhili Shen}, \bibinfo{person}{Zihang Xi}, \bibinfo{person}{Ying He}, \bibinfo{person}{Wei Tong}, \bibinfo{person}{Jingyu Hua}, {and} \bibinfo{person}{Sheng Zhong}.} \bibinfo{year}{2024}\natexlab{}.
\newblock \bibinfo{title}{The Fire Thief Is Also the Keeper: Balancing Usability and Privacy in Prompts}.
\newblock
\showeprint[arxiv]{2406.14318}~[cs.CR]


\bibitem[Siyan et~al\mbox{.}(2025)]%
        {siyan-etal-2025-papillon}
\bibfield{author}{\bibinfo{person}{Li Siyan}, \bibinfo{person}{Vethavikashini~Chithrra Raghuram}, \bibinfo{person}{Omar Khattab}, \bibinfo{person}{Julia Hirschberg}, {and} \bibinfo{person}{Zhou Yu}.} \bibinfo{year}{2025}\natexlab{}.
\newblock \showarticletitle{{PAPILLON}: Privacy Preservation from {I}nternet-based and Local Language Model Ensembles}. In \bibinfo{booktitle}{\emph{Proceedings of the 2025 Conference of the Nations of the Americas Chapter of the Association for Computational Linguistics: Human Language Technologies (Volume 1: Long Papers)}}. \bibinfo{publisher}{Association for Computational Linguistics}, \bibinfo{address}{Albuquerque, New Mexico}, \bibinfo{pages}{3371--3390}.
\newblock
\href{https://doi.org/10.18653/v1/2025.naacl-long.173}{doi:\nolinkurl{10.18653/v1/2025.naacl-long.173}}


\bibitem[Solove(2006)]%
        {solove2006taxonomy}
\bibfield{author}{\bibinfo{person}{Daniel~J. Solove}.} \bibinfo{year}{2006}\natexlab{}.
\newblock \showarticletitle{A Taxonomy of Privacy}.
\newblock \bibinfo{journal}{\emph{University of Pennsylvania Law Review}} \bibinfo{volume}{154}, \bibinfo{number}{3} (\bibinfo{year}{2006}), \bibinfo{pages}{477--564}.
\newblock


\bibitem[Staab et~al\mbox{.}(2024)]%
        {staab2024beyondmemorization}
\bibfield{author}{\bibinfo{person}{Robin Staab}, \bibinfo{person}{Mark Vero}, \bibinfo{person}{Mislav Balunovic}, {and} \bibinfo{person}{Martin Vechev}.} \bibinfo{year}{2024}\natexlab{}.
\newblock \showarticletitle{Beyond Memorization: Violating Privacy via Inference with Large Language Models}. In \bibinfo{booktitle}{\emph{International Conference on Learning Representations (ICLR 2024)}}. \bibinfo{publisher}{OpenReview.net}.
\newblock
\showeprint[arxiv]{2310.07298}~[cs.AI]


\bibitem[Sun et~al\mbox{.}(2025)]%
        {sun2025multipriv}
\bibfield{author}{\bibinfo{person}{Xiongtao Sun}, \bibinfo{person}{Hui Li}, \bibinfo{person}{Jiaming Zhang}, {et~al\mbox{.}}} \bibinfo{year}{2025}\natexlab{}.
\newblock \bibinfo{title}{MultiPriv: Benchmarking Individual-Level Privacy Reasoning in Vision-Language Models}.
\newblock \bibinfo{howpublished}{arXiv}.
\newblock
\shownote{arXiv:2511.16940}.
\newblock


\bibitem[Sweeney(2002a)]%
        {sweeney2002k}
\bibfield{author}{\bibinfo{person}{Latanya Sweeney}.} \bibinfo{year}{2002}\natexlab{a}.
\newblock \showarticletitle{k-anonymity: A model for protecting privacy}.
\newblock \bibinfo{journal}{\emph{International Journal of Uncertainty, Fuzziness and Knowledge-Based Systems}} \bibinfo{volume}{10}, \bibinfo{number}{5} (\bibinfo{year}{2002}), \bibinfo{pages}{557--570}.
\newblock


\bibitem[Sweeney(2002b)]%
        {sweeney2002kanonymity}
\bibfield{author}{\bibinfo{person}{Latanya Sweeney}.} \bibinfo{year}{2002}\natexlab{b}.
\newblock \showarticletitle{k-anonymity: A Model for Protecting Privacy}.
\newblock \bibinfo{journal}{\emph{International Journal of Uncertainty, Fuzziness and Knowledge-Based Systems}} \bibinfo{volume}{10}, \bibinfo{number}{5} (\bibinfo{year}{2002}), \bibinfo{pages}{557--570}.
\newblock


\bibitem[Tang et~al\mbox{.}(2022)]%
        {tang-etal-2022-confidant}
\bibfield{author}{\bibinfo{person}{Brian Tang}, \bibinfo{person}{Dakota Sullivan}, \bibinfo{person}{Bengisu Cagiltay}, \bibinfo{person}{Varun Chandrasekaran}, \bibinfo{person}{Kassem Fawaz}, {and} \bibinfo{person}{Bilge Mutlu}.} \bibinfo{year}{2022}\natexlab{}.
\newblock \showarticletitle{{CONFIDANT}: A Privacy Controller for Social Robots}.
\newblock \bibinfo{journal}{\emph{CoRR}}  \bibinfo{volume}{abs/2201.02712} (\bibinfo{year}{2022}).
\newblock
\showeprint[arXiv]{2201.02712}~[cs.RO]


\bibitem[TechRadar(2025)]%
        {techradar2025urbanvpn}
\bibfield{author}{\bibinfo{person}{TechRadar}.} \bibinfo{year}{2025}\natexlab{}.
\newblock \bibinfo{title}{This Google Chrome extension has been silently stealing every {AI} prompt its users enter}.
\newblock \bibinfo{howpublished}{TechRadar}.
\newblock
\urldef\tempurl%
\url{https://www.techradar.com/pro/security/this-google-chrome-extension-has-been-silently-stealing-every-ai-prompt-its-users-enter}
\showURL{%
\tempurl}


\bibitem[Xie et~al\mbox{.}(2026)]%
        {repo}
\bibfield{author}{\bibinfo{person}{Yaxuan Xie}, \bibinfo{person}{Pengcheng Xia}, \bibinfo{person}{Liu Wang}, {and} \bibinfo{person}{Haoyu Wang}.} \bibinfo{year}{2026}\natexlab{}.
\newblock \bibinfo{title}{{PrivGate} Artifact}.
\newblock \bibinfo{howpublished}{\url{https://github.com/UnrealdDei/PrivGate}}.
\newblock


\bibitem[Yue et~al\mbox{.}(2021)]%
        {yue-etal-2021-differential}
\bibfield{author}{\bibinfo{person}{Xiang Yue}, \bibinfo{person}{Minxin Du}, \bibinfo{person}{Tianhao Wang}, \bibinfo{person}{Yaliang Li}, \bibinfo{person}{Huan Sun}, {and} \bibinfo{person}{Sherman S.~M. Chow}.} \bibinfo{year}{2021}\natexlab{}.
\newblock \showarticletitle{Differential Privacy for Text Analytics via Natural Text Sanitization}. In \bibinfo{booktitle}{\emph{Findings of the Association for Computational Linguistics: ACL-IJCNLP 2021}}, \bibfield{editor}{\bibinfo{person}{Chengqing Zong}, \bibinfo{person}{Fei Xia}, \bibinfo{person}{Wenjie Li}, {and} \bibinfo{person}{Roberto Navigli}} (Eds.). \bibinfo{publisher}{Association for Computational Linguistics}, \bibinfo{pages}{3853--3866}.
\newblock


\bibitem[Zhang et~al\mbox{.}(2025)]%
        {zhang-etal-2025-dyntext}
\bibfield{author}{\bibinfo{person}{Juhua Zhang}, \bibinfo{person}{Zhiliang Tian}, \bibinfo{person}{Minghang Zhu}, {et~al\mbox{.}}} \bibinfo{year}{2025}\natexlab{}.
\newblock \showarticletitle{{DYNTEXT}: Semantic-Aware Dynamic Text Sanitization for Privacy-Preserving {LLM} Inference}. In \bibinfo{booktitle}{\emph{Findings of ACL 2025}}. \bibinfo{publisher}{Association for Computational Linguistics}, \bibinfo{pages}{20243--20255}.
\newblock


\bibitem[Zhang et~al\mbox{.}(2024)]%
        {zhang-etal-2024-fairgame}
\bibfield{author}{\bibinfo{person}{Zhiping Zhang}, \bibinfo{person}{Michelle Jia}, \bibinfo{person}{Hao-Ping Lee}, {et~al\mbox{.}}} \bibinfo{year}{2024}\natexlab{}.
\newblock \showarticletitle{``It’s a Fair Game'', or Is It? Examining How Users Navigate Disclosure Risks and Benefits When Using {LLM}-Based Conversational Agents}. In \bibinfo{booktitle}{\emph{Proceedings of the CHI Conference on Human Factors in Computing Systems (CHI '24)}}. \bibinfo{publisher}{ACM}, \bibinfo{address}{Honolulu, HI, USA}.
\newblock


\bibitem[Zhao et~al\mbox{.}(2024)]%
        {zhao2024wildchat}
\bibfield{author}{\bibinfo{person}{Wenting Zhao}, \bibinfo{person}{Xiang Ren}, \bibinfo{person}{Jack Hessel}, \bibinfo{person}{Claire Cardie}, \bibinfo{person}{Yejin Choi}, {and} \bibinfo{person}{Yuntian Deng}.} \bibinfo{year}{2024}\natexlab{}.
\newblock \showarticletitle{WildChat: 1M ChatGPT Interaction Logs in the Wild}.
\newblock \bibinfo{journal}{\emph{arXiv preprint arXiv:2405.01470}} (\bibinfo{year}{2024}).
\newblock


\bibitem[Zhou et~al\mbox{.}(2025a)]%
        {zhou2025operationalizing}
\bibfield{author}{\bibinfo{person}{Jijie Zhou}, \bibinfo{person}{Niloofar Mireshghallah}, {and} \bibinfo{person}{Tianshi Li}.} \bibinfo{year}{2025}\natexlab{a}.
\newblock \bibinfo{title}{Operationalizing Data Minimization for Privacy-Preserving {LLM} Prompting}.
\newblock
\showeprint[arxiv]{2510.03662}~[cs.CR]


\bibitem[Zhou et~al\mbox{.}(2025b)]%
        {zhou2025rescriber}
\bibfield{author}{\bibinfo{person}{Jijie Zhou}, \bibinfo{person}{Eryue Xu}, \bibinfo{person}{Yaoyao Wu}, {and} \bibinfo{person}{Tianshi Li}.} \bibinfo{year}{2025}\natexlab{b}.
\newblock \showarticletitle{Rescriber: Smaller-{LLM}-Powered User-Led Data Minimization for {LLM}-Based Chatbots}. In \bibinfo{booktitle}{\emph{Proceedings of the 2025 {CHI} Conference on Human Factors in Computing Systems ({CHI} 2025), Yokohama, Japan, 26 April 2025--1 May 2025}}. \bibinfo{publisher}{ACM}, \bibinfo{address}{Yokohama, Japan}, \bibinfo{pages}{246:1--246:28}.
\newblock


\bibitem[Zhou et~al\mbox{.}(2023)]%
        {zhou-etal-2023-textobfuscator}
\bibfield{author}{\bibinfo{person}{Xin Zhou}, \bibinfo{person}{Yi Lu}, \bibinfo{person}{Ruotian Ma}, {et~al\mbox{.}}} \bibinfo{year}{2023}\natexlab{}.
\newblock \showarticletitle{{T}ext{O}bfuscator: Making Pre-trained Language Model a Privacy Protector via Obfuscating Word Representations}. In \bibinfo{booktitle}{\emph{Findings of ACL 2023}}. \bibinfo{publisher}{Association for Computational Linguistics}, \bibinfo{pages}{5459--5473}.
\newblock


\end{thebibliography}
